# Effects of ferromagnetic-core coupling and applied field orientation on AC loss and dynamic resistance in DC-carrying REBCO double-pancake coils

**Wenhao Li[1,2,*], Ben George Koshy[2], Yueming Sun[2], Shuangrong You[3], Difan Zhou[1], Chuanbing Cai[1,*] and Zhenan Jiang[2,*]**

[1] Shanghai Key Laboratory of High Temperature Superconductors, Department of Physics, Shanghai University, Shanghai 200444, People’s Republic of China

[2] Robinson Research Institute, Victoria University of Wellington, Wellington 6140, New Zealand

[3] School of Engineering, The University of Edinburgh, Edinburgh EH9 3DW, United Kingdom

* Corresponding authors

**E-mail:** wenhaoli@shu.edu.cn, cbcai@t.shu.edu.cn and zhenan.jiang@vuw.ac.nz

## Abstract

In high-temperature superconducting (HTS) applications, DC-carrying REBCO coils exposed to AC magnetic fields generate magnetization and dynamic losses, reducing efficiency and increasing operational risk. However, how ferromagnetic coupling and applied field orientation affect dynamic resistance and AC loss in REBCO coils remains unclear. This work combines experiments and simulations to compare two identical six-turn REBCO double-pancake coils (DPCs) with and without a High Flux (HF) core. Experiments were conducted mainly at 77 K with AC fields up to 100 mT and orientations from transverse to axial. Simulations further examined a 20-turn HF-core DPC at 77 K and additional 65 K cases for temperature scaling. The HF core retains ferromagnetic field-reshaping effects with minimal hysteresis loss. HF-core flux concentration increases AC loss and dynamic resistance under transverse fields; the innermost turn exhibits the highest loss and earliest flux-flow onset, with high-field losses generally decreasing outward. Under axial fields, the HF core deflects flux near its ends, generating local normal fields on the coil surface and causing non-negligible dissipation. This axial-flux deflection also causes dynamic resistance and low-field magnetization loss of the HF-core DPC to vary markedly with field angle even at a fixed transverse field component ($B_{\mathrm{a,\,tr}}$). The air-core DPC’s dynamic resistance is likewise not governed by $B_{\mathrm{a,\,tr}}$ alone due to the tape’s $J_{\mathrm{c}}(B, \theta)$ dependence. The angular behavior of total loss follows magnetization loss at low fields; at high fields, loss-component superposition makes it more closely governed by $B_{\mathrm{a,\,tr}}$ before flux-flow onset. In a compact core-coil configuration, the strong-coupling-enhanced DC bias field enables dynamic loss to exceed magnetization loss. Furthermore, losses and dynamic resistance in both DPCs scale across temperatures based on the coil critical current.

## 1. Introduction

With excellent current-carrying capabilities and negligible DC loss [1], $(RE)Ba_2Cu_3O_{7-\delta}$ (REBCO, where RE denotes ‘rare earth’) coils are promising for large-scale electrical applications, including high-temperature superconducting (HTS) motors [2, 3], electromagnetic suspension systems [4], superconducting switches [5], and fault current limiters [6]. In these applications, REBCO coils typically carry a DC transport current while exposed to time-varying magnetic fields. These fields generate magnetization loss; once the field amplitude exceeds the threshold field, dynamic loss also arises [7]. The resulting total loss imposes a parasitic heat load [8], reduces device efficiency, and increases cooling costs [9]. Under high-current or high-field conditions, the onset of flux-flow resistance can sharply increase loss and quench risk [10]. Understanding dynamic resistance and total loss is therefore essential for the design and safe operation of HTS power devices.

Previous studies have investigated the effects of field amplitude, orientation, and frequency on the magnetization loss of REBCO coils without transport current [11, 12]. For DC-carrying coils, a 2D axisymmetric model analyzed the total loss of a REBCO DPC without separating its components [13], while racetrack-coil measurements at low temperature and high field were limited to 20 mHz [14, 15]. Numerical studies considered the effects of temperature, current, field amplitude, frequency, and DC bias field [16-19], but lacked experimental validation. Other works measured either transport loss alone [20] or total loss and its components under AC fields of 72–145 Hz with field amplitudes up to 100 mT [21, 22]. However, the available field range was insufficient to experimentally observe the linear rise region of dynamic resistance in REBCO coils. In practical applications, REBCO coils are exposed to AC fields with arbitrary orientations, and field angle can significantly affect the electromagnetic characteristics of REBCO coated conductors (CCs) [23-25]. Nevertheless, a comprehensive study on the dynamic resistance and total loss of REBCO coils under various field orientations is still lacking. Notably, most previous studies have focused on DC-carrying coils without ferromagnetic coupling. Air-core field windings have low weight and low synchronous reactance. Meanwhile, they generally require more HTS wire and are more directly subjected to electromagnetic forces [26, 27].

Another widely adopted approach is to incorporate iron cores into HTS magnets [28-36]. Ferromagnetic materials can reduce magnetic reluctance and the required amount of HTS tape, while providing mechanical support. Meanwhile, their inclusion introduces additional weight and iron losses. Due to the finite permeability, finite dimensions, and structural discontinuities of practical ferromagnetic circuits, fringing fields, leakage flux, and spatial harmonics can expose DC field windings to time-varying magnetic fields [37-41]. In particular, at axial ends, pole edges, and near-air-gap surfaces of iron-core HTS magnets, magnetic flux spreading and deflection can become more pronounced, exposing nearby windings to AC fields with complex orientations. However, studies of ferromagnetic effects on AC loss in HTS components have mainly considered pure AC operating conditions [42-47]. Power dissipation in DC-carrying coils under time-varying leakage fields has been studied only in specific iron-core-coupled devices [48, 49], without systematically analyzing the loss components. To date, how ferromagnetic coupling affects the dynamic resistance and total loss of REBCO coils remains unclear.

A major experimental challenge is that iron loss in steel-core HTS coil assemblies is non-negligible and difficult to isolate from the superconducting loss. Indirect subtraction can introduce significant errors [47], while eddy currents in metallic cores can generate additional magnetic fields and heat, further affecting the measurements. To retain the main flux-concentration and field-redistribution effects of ferromagnetic materials while minimizing these interferences, this work uses a low-loss High Flux (HF) powder core [50] instead of a steel core. Its distributed-gap structure suppresses eddy currents, while the material exhibits low hysteresis loss [51], allowing the measured loss to remain dominated by the superconducting loss under most conditions. The short-core geometry provides a controlled platform for studying field-redistribution mechanisms associated with axial ends, salient-pole edges, and near-air-gap regions of iron-core HTS magnets.

This study combines experiments and simulations to investigate two identically sized three-turn-per-pancake REBCO DPCs (six turns in total) with and without an HF core. The small turn count enables experimental observation of the linear rise region of dynamic resistance within the available field range. Experiments are conducted mainly at 77 K with AC fields up to 100 mT; together, experiments and simulations cover field angles from 0° (transverse) to 90° (axial). First, the effects of HF-core-induced flux concentration, end-region axial-flux deflection, and the tape’s $J_c(B, \theta)$ dependence on magnetization loss and dynamic resistance across field orientations are studied. The angular variations of magnetization loss and dynamic resistance at a fixed transverse field component are further investigated to determine whether the transverse field alone governs both quantities. The joint influence of loss components on the angular behavior of total loss is also analyzed. The investigation then extends to compact and 20-turn configurations: the compact case evaluates changes in loss-component fractions caused by strong-coupling-enhanced DC bias and flux concentration, while the 20-turn case compares loss and dynamic resistance among turns. Finally, the analysis is extended to 65 K to examine whether the $I_{c,\,coil}$-based temperature-scaling method in [16] applies to both air-core and HF-core DPCs under transverse fields.

## 2. Experimental method

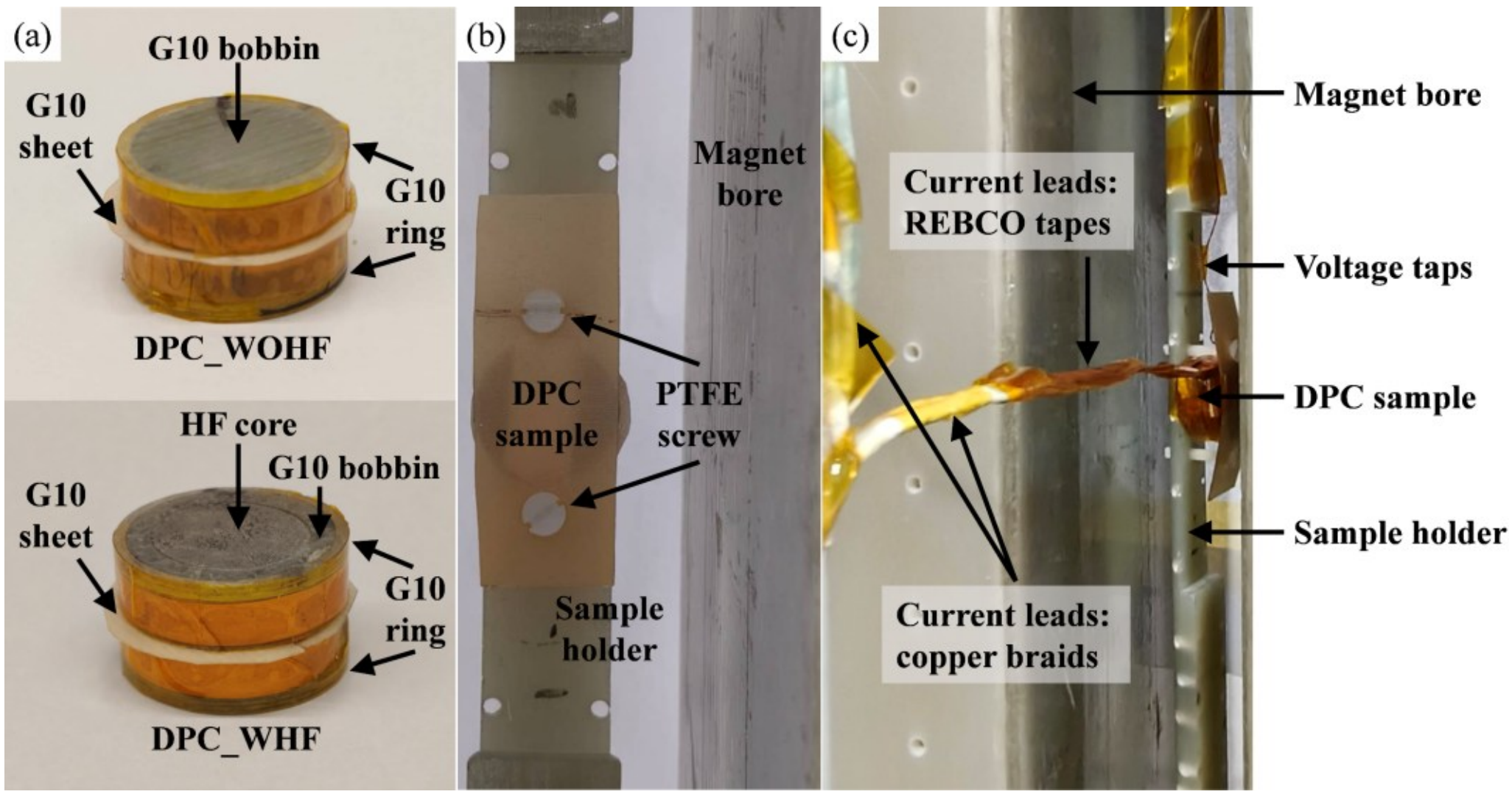

**Figure 1.** (a) Two fabricated REBCO DPCs without and with the HF core. (b) Setup for zero-current magnetization loss measurements. (c) Setup for dynamic resistance and total loss measurements.

The DPC samples were wound from Kapton-insulated 4 mm-wide REBCO tapes. As shown in figure 1(a), each DPC consists of two three-turn pancake coils separated by a 0.2 mm-thick G10 sheet. The small turn count was selected so that the dynamic resistance could reach the linear region due to the small shielding effect of the turns within the available applied field range [52]. The air-core DPC, denoted as DPC_WOHF, was wound on a solid cylindrical G10 bobbin; the HF-core DPC, denoted as DPC_WHF, was wound on a hollow G10 bobbin with the same outer diameter. The hollow bobbin accommodated a cylindrical HF core, leaving a 2.0 mm radial gap between the core and the DPC inner surface. Both DPCs were fitted with 1.9 mm-thick G10 rings at both ends, which, in DPC_WHF, define the axial spacing between the winding and the core ends. Detailed sample specifications are listed in Table 1. This HF core consists of 50% iron and 50% nickel [50]. Its distributed-gap powder structure suppresses eddy currents and exhibits low hysteresis loss, so that the measured losses mainly reflect the superconducting loss. The self-field critical currents of DPC_WOHF and DPC_WHF at 77 K, measured using the four-probe method with a 1 μV/cm criterion, were 82.9 A and 78.5 A, respectively, as shown in Appendix A.

**Table 1.** Specifications of the REBCO tape, DPC and HF core.

| | Parameters | Value |
|---|---|---|
| REBCO tape | Manufacturer | SuperPower |
| | Tape type | SCS4050 M3 AP |
| | Tape width (mm) | 4.0 |
| | Tape thickness (mm) | 0.1 |
| | GdBCO layer thickness ($\mu$m) | 1.0 |
| | Substrate | Hastelloy |
| | $I_c$ at 77 K, s.f. (A) | 89.0 |
| | $I_c$ at 65 K, s.f. (A) | 209.0 |
| REBCO DPC | Number of turns | 3 × 2 |
| | Inner diameter (mm) | 18.0 |
| | Outer diameter (mm) | 19.1 |
| | Height (mm) | 8.2 |
| | REBCO tape length per DPC (cm) | 36.8 |
| | $I_c$ at 77 K of DPC_WOHF, s.f. (A) | 82.9 |
| | $I_c$ at 77 K of DPC_WHF, s.f. (A) | 78.5 |
| HF core | Material name | High Flux 60μ [50] |
| | Diameter (mm) | 14.0 |
| | Height (mm) | 12.0 |
| | Saturation flux density (T) | 1.5 |

s.f. denotes self-field.

The magnetization loss under both zero-current and current-carrying conditions was measured using the calibration-free method [53, 54]. Figure 1(b) shows the zero-current measurement setup without current leads or voltage signal wires: the DPC assembly was fixed on the rotatable sample holder and centered in the AC magnet bore. The applied field angle ($\alpha$) was adjusted by rotating the sample holder and determined using a one-turn pick-up coil; $\alpha = 0°$ and $90°$ denote transverse and axial fields, respectively, as shown in figure 2(b). The AC magnet generated sinusoidal magnetic fields with amplitudes up to 100 mT at resonant frequencies of 72.73 Hz and 145.51 Hz. The corresponding zero-current magnetization loss ($Q_{m0}$) served as the baseline reference for the current-carrying measurements [7].

Figure 1(c) shows the current-carrying measurement setup. The current leads consisted of paired 4 mm-wide REBCO tapes and insulated copper braids; the paired REBCO leads were placed close together and parallel to the applied field. Twisted voltage wires were soldered on the ends of the DPC, and the effective distance between the voltage taps was 36.8 cm. The DC transport current ($I_{dc}$) was normalized by the self-field critical current of each coil assembly ($I_{c, coil}$) to define the load ratio $i = I_{dc}/I_{c, coil}$, ranging from 0.1 to 0.7. The current-carrying magnetization loss was obtained as $Q_{m, i} = Q_{m, lead}(i) - Q_{m, lead}(0) + Q_{m0}$ [55], where $Q_{m, lead}(i)$ and $Q_{m, lead}(0)$ are the magnetization losses measured with the current leads attached at load ratio $i$ and $I_{dc} = 0$, respectively. For DPC_WOHF, $Q_{m0}$ and $Q_{m, i}$ correspond to the magnetization loss of the REBCO coil; for DPC_WHF, both include the REBCO-coil magnetization loss and HF-core loss; the two contributions were separated only in the simulations. Dynamic resistance and the corresponding dynamic loss were obtained from the measured voltage averaged over one complete

AC-field cycle using the four-probe method [56]. The total loss was obtained by summing the magnetization loss and dynamic loss. At 77 K, both zero-current and current-carrying measurements were performed, whereas at 65 K only $Q_{m0}$ was measured.

## 3. Numerical method

### *3.1. 3D T-A formulation and simulation parameters*

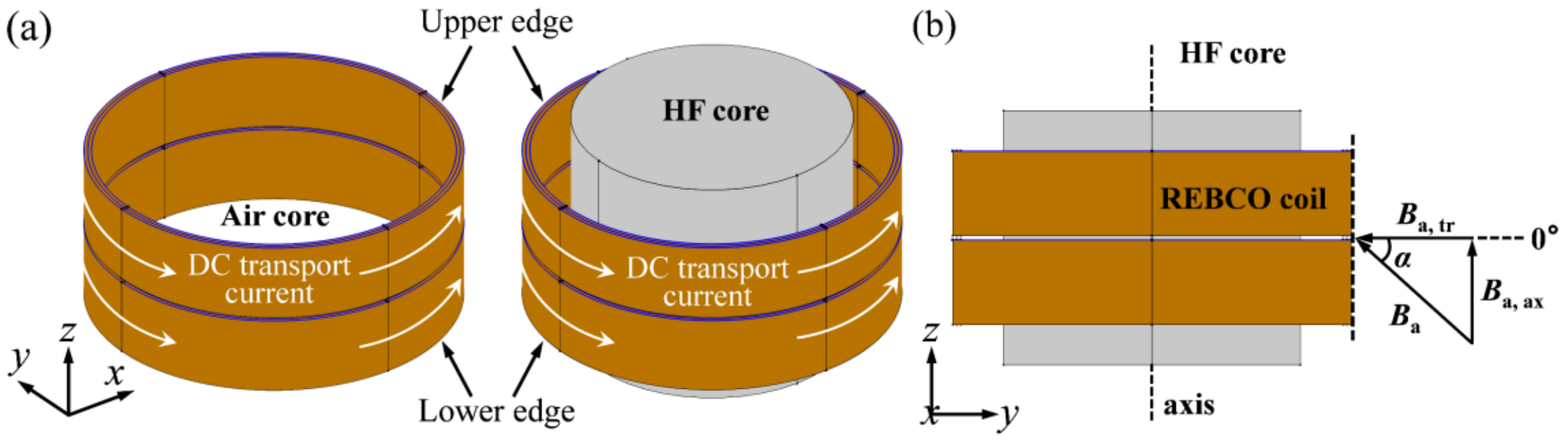

**Figure 2.** (a) Isometric views of DPC_WOHF and DPC_WHF carrying a DC transport current; (b) *ZY*-plane view of DPC_WHF showing the field angle, $\alpha$, applied-field amplitude, $B_a$, and its transverse and axial components, $B_{a, tr}$ and $B_{a, ax}$, respectively.

The electromagnetic characteristics of DPC_WOHF and DPC_WHF were simulated in COMSOL Multiphysics using the 3D ***T-A*** formulation [57], in which the current vector potential $\boldsymbol{T}$ is solved in the superconducting layer and the magnetic vector potential $\boldsymbol{A}$ is solved in the whole domain. As shown in figure 2(a), the model dimensions were consistent with the experimental samples listed in Table 1. The multilayer REBCO tape was simplified by modeling only the superconducting layer as a thin sheet, with a radial spacing of 0.19 mm between adjacent turns. A cylindrical air domain was used, with its radius and height set to 3.5 and 6 times the outer radius and height of the DPC, respectively. A mapped mesh was applied to the superconducting sheet, with 12 and 100 elements along the tape width and coil circumference, respectively.

The superconducting behavior is determined by the ***E-J*** power law [58]:

$$\boldsymbol{E} = \frac{E_c}{J_c(B, \theta)} \left| \frac{\boldsymbol{J}}{J_c(B, \theta)} \right|^{n(B, \theta)-1} \boldsymbol{J}, \tag{1}$$

where $\boldsymbol{E}$ is the electric field, $E_c = 10^{-4}$ V/m is the critical electric field, and $J_c(B, \theta)$ and $n(B, \theta)$ are the field- and angle-dependent critical current density and flux creep exponent, respectively.

The $I_c(B, \theta)$ and $n(B, \theta)$ data of the SuperPower tape at 77 K and 65 K were measured by the SuperCurrent system at Robinson Research Institute, Victoria University of Wellington [59], as shown in Appendix B.1. Here, $\theta$ is the angle between the applied field and the normal to the wide face of the tape. Figure B2 replots the 77 K $J_c$ values derived from the measured $I_c(B, \theta)$ data as functions of the applied field amplitude $B_a$ and its perpendicular component ($B_{a, \perp} = B_a \cos\theta$), to support the discussion of the angular dependence of losses. The $n(B, \theta)$ and the self-field-corrected $J_c(B, \theta)$ [60] were incorporated into the 3D model by bivariate interpolation to construct lookup tables for $n(B_{\parallel}, B_{\perp})$ and $J_c(B_{\parallel}, B_{\perp})$. The local field components parallel and perpendicular to the wide face of the tape, $B_{\parallel}$ and $B_{\perp}$, respectively, were used to query the lookup tables for the corresponding $J_c$ and $n$ values.

The *B-H* curve and hysteresis loss data used in the HF-core model are summarized in Appendix B.2 (figure B3). Since the magnetization characteristics of the High Flux material are nearly identical at room and cryogenic temperatures, the room-temperature *B-H* curve from the COMSOL material database was used in the cryogenic simulations [51]. Considering the stable cryogenic magnetic characteristics of metal powder cores, the hysteresis loss data measured at 77 K were also used in the 65 K simulations [51]. Since eddy-current loss in the HF core is negligible, only hysteresis loss was considered in the HF-core loss calculation. For cases in sections 4.4 and 4.5 without measured $I_{\mathrm{c,\,coil}}$, the 3D ***T-A*** model was used to determine $I_{\mathrm{c,\,coil}}$, using the 1 μV/cm average electric field criterion.

## *3.2. Loss simulation in the REBCO coil and HF core*

The simulation method for the magnetization loss without transport current is detailed in [61]. For the DC-current cases, a two-step procedure was used. First, the DC current was ramped at 10 A/s using Dirichlet boundary conditions:

$$I_{\mathrm{dc}} = (T_2 - T_1) \cdot \delta, \tag{2}$$

where $T_1$ and $T_2$ are the current vector potentials at the upper and lower edges of each pancake coil, respectively, and $\delta = 1\ \mu\mathrm{m}$ is the thickness of the superconducting layer. Once the ramp current reached the target value $I_{\mathrm{dc}}$, a spatially uniform sinusoidal AC magnetic field was applied through the air-domain boundaries:

$$B_{\mathrm{e}}(t) = B_{\mathrm{a}} \sin(2\pi f t), \tag{3}$$

where $t$ is the time from the start of the AC field, $B_{\mathrm{a}}$ and $f$ are the amplitude and frequency of the applied field, respectively. $B_{\mathrm{a,\,tr}} = B_{\mathrm{a}}\cos\alpha$ and $B_{\mathrm{a,\,ax}} = B_{\mathrm{a}}\sin\alpha$ are the amplitudes of the transverse and axial applied-field components, respectively, as shown in figure 2(b). The total loss of the REBCO coil was obtained by integrating the $\boldsymbol{E} \cdot \boldsymbol{J}$ power density, while the dynamic loss/resistance ($Q_{\mathrm{d}}/R_{\mathrm{dyn}}$) was calculated based on the average electric field. The magnetization loss was then obtained by subtracting the dynamic loss from the total loss. Detailed simulation procedures can be found in our previous work [21, 25]. To avoid the initial transient response, the loss quantities for the DC-current simulations were calculated over the fifth AC cycle after the onset of the AC field, i.e. from $4T$ to $5T$, where $T = 1/f$.

For DPC_WHF, the self-field generated by the DC transport current produces a DC bias field in the HF core. The static DC bias does not itself contribute to the cyclic hysteresis loss; in this model, the hysteresis loss is determined by the swing of the AC magnetic field [50, 62]. To determine the local AC flux-density amplitude, $B_{\mathrm{m}}(x, y, z)$, the peak-to-peak swing of each flux-density component over the selected AC cycle was first calculated as:

$$\Delta B_k = \max_{t \in [t_s,\, t_s+T]} B_k - \min_{t \in [t_s,\, t_s+T]} B_k, k = x, y, z, \tag{4}$$

where $t_{\mathrm{s}}$ is the start of the selected AC cycle. For simulations with DC transport current, $t_{\mathrm{s}} = 4T$; for zero-current simulations, $t_{\mathrm{s}} = T$, with the magnetization loss also calculated over this second AC cycle. The local AC flux-density amplitude is then given by:

$$B_{\mathrm{m}}(x, y, z) = \frac{1}{2}\Delta B = \frac{1}{2}\sqrt{\Delta B_x^2 + \Delta B_y^2 + \Delta B_z^2}. \tag{5}$$

The HF-core hysteresis loss per cycle was calculated by integrating the local loss density over the volume:

$$Q_{\mathrm{HF}} = \iiint_V f_{\mathrm{LUT}}\,(B_{\mathrm{m}}(x, y, z))dV, \tag{6}$$

where $f_{\mathrm{LUT}}(B_{\mathrm{m}}(x, y, z))$ was obtained by interpolating the previously measured 77 K hysteresis-loss-density data shown in figure B3(b) of appendix B.2, and $V$ is the volume of the HF core. Therefore, the total loss of the HF-core DPC, $Q_{\mathrm{tot_WHF}}$, is the sum of the superconducting coil loss ($Q_{\mathrm{SC}}$) and the hysteresis loss of the HF core ($Q_{\mathrm{HF}}$).

# 4. Results and discussion

## *4.1. Magnetization loss*

### *4.1.1. Zero-current magnetization loss under transverse and axial fields*

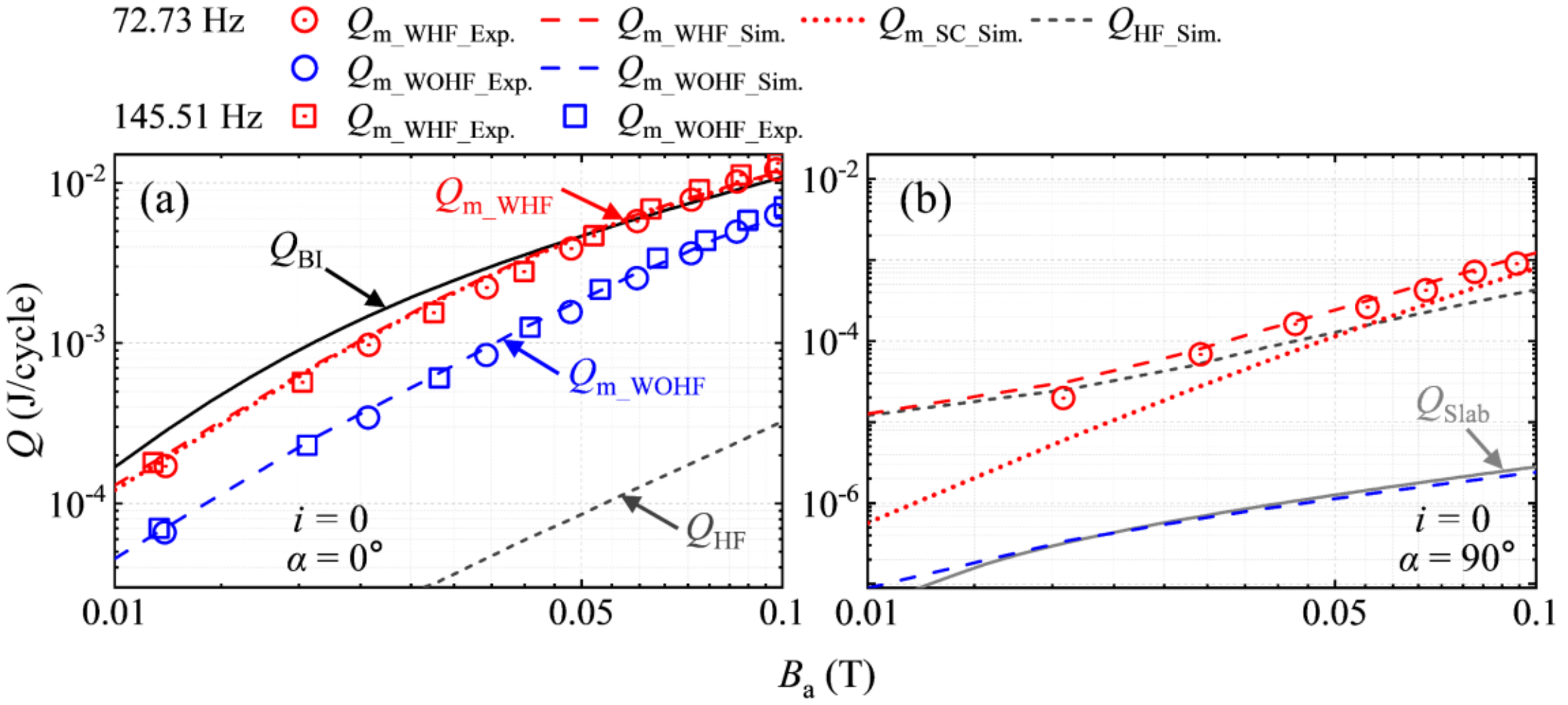

**Figure 3.** Magnetization loss of the DPCs with and without the HF core versus $B_{\mathrm{a}}$ at $i = 0$ and 77 K for (a) $\alpha = 0°$ and (b) $\alpha = 90°$.

Figure 3 shows the magnetization loss of DPC_WOHF and DPC_WHF ($Q_{\mathrm{m_WOHF}}$ and $Q_{\mathrm{m_WHF}}$) at $i = 0$ and 77 K under transverse ($\alpha = 0°$) and axial ($\alpha = 90°$) applied fields. The simulations agree well with the corresponding measurements. For reference, the analytical single-tape results calculated using the Brandt–Indenbom equation [63] ($Q_{\mathrm{BI}}$) and the slab model [64] ($Q_{\mathrm{slab}}$), with the length set equal to the tape length in the DPC, are also plotted. For DPC_WHF, $Q_{\mathrm{m_WHF}}$ consists of the superconductor loss ($Q_{\mathrm{m_SC}}$) and the HF-core loss ($Q_{\mathrm{HF}}$).

As shown in figure 3(a), under the transverse field, $Q_{\mathrm{m_WOHF}}$ remains below $Q_{\mathrm{BI}}$, whereas $Q_{\mathrm{m_WHF}}$ is consistently higher than $Q_{\mathrm{m_WOHF}}$ and even exceeds $Q_{\mathrm{BI}}$ as $B_{\mathrm{a}}$ increases. Figure 4(a) clarifies this contrast through the distributions of the magnitude of the magnetic flux density component perpendicular to the wide face of the tape, $|B_{\mathrm{perp}}|$. For DPC_WOHF, coil shielding and the cylindrical geometry reduce $|B_{\mathrm{perp}}|$ over much of the tape surface, whereas the HF core attracts and redirects the magnetic flux toward its cylindrical surface, thereby increasing $|B_{\mathrm{perp}}|$ on the adjacent coil surface. Compared with DPC_WOHF, the enhanced $|B_{\mathrm{perp}}|$ in DPC_WHF extends over a wider azimuthal range, enlarging the flux-penetration regions highlighted by the red dashed circles. Meanwhile, the $Q_{\mathrm{m_WHF}}$ and $Q_{\mathrm{m_SC}}$ curves nearly overlap, with $Q_{\mathrm{HF}}$ more than one order of magnitude lower than $Q_{\mathrm{m_SC}}$. The absence of obvious frequency dependence indicates that eddy current loss in the HF core is negligible over the investigated range.

Under the axial field, figure 3(b) shows that $Q_{\mathrm{m_WOHF}}$ closely follows $Q_{\mathrm{slab}}$, consistent with the applied field being parallel to the wide face of the tape. For DPC_WHF, $Q_{\mathrm{m_SC}}$ becomes more than two orders of magnitude higher than $Q_{\mathrm{m_WOHF}}$ as $B_{\mathrm{a}}$ increases. Figure 4(b) explains this enhancement: the HF core strongly deflects the axial magnetic flux, which enters through the lower end of the core and exits through the upper end. This deflection generates local $|B_{\mathrm{perp}}|$ on the coil surface. Owing to rotational symmetry, the resulting $|B_{\mathrm{perp}}|$ regions form nearly uniform circumferential bands near the upper and lower ends of the DPC, as highlighted by the red dashed circles. Furthermore, at low $B_{\mathrm{a}}$, $Q_{\mathrm{HF}}$ is the larger component of $Q_{\mathrm{m_WHF}}$, whereas $Q_{\mathrm{m_SC}}$ becomes dominant as the core-induced $|B_{\mathrm{perp}}|$ increases with $B_{\mathrm{a}}$. Thus, the HF core results in substantial superconducting loss even when the applied field is nominally parallel to the wide face of the tape.

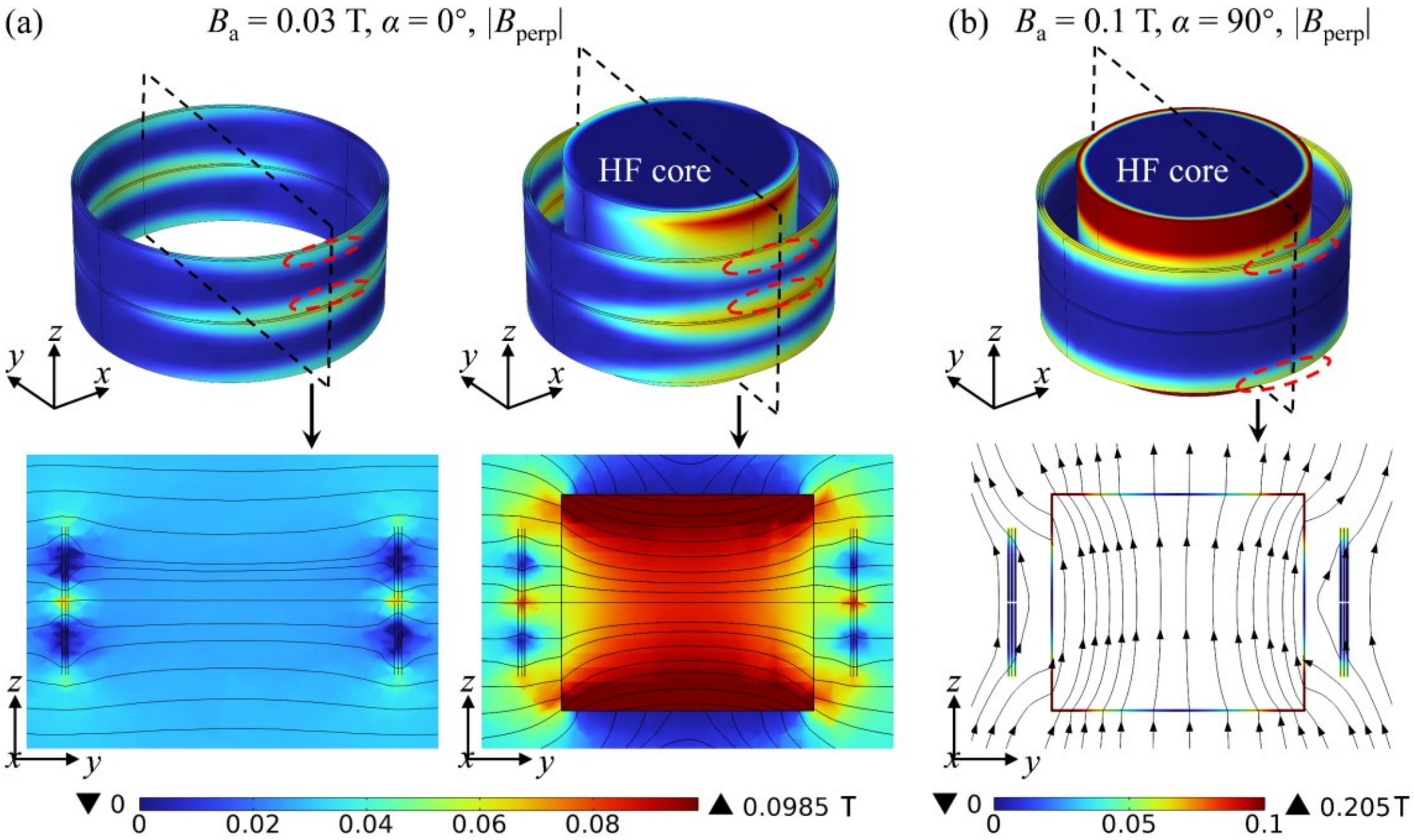

**Figure 4.** Surface distributions of $|B_{\mathrm{perp}}|$, the magnitude of the magnetic flux density perpendicular to the tape, at $i = 0$ and $t = 1.25/f$: (a) DPC_WOHF and DPC_WHF at $B_{\mathrm{a}} = 0.03$ T and $\alpha = 0°$; (b) DPC_WHF at $B_{\mathrm{a}} = 0.1$ T and $\alpha = 90°$. Corresponding *ZY*-plane cross sections with field streamlines are also shown.

### *4.1.2. Angular dependence of magnetization loss*

Figure 5 shows $\Gamma_{\mathrm{m}} = Q_{\mathrm{m}}/B_{\mathrm{a}}^{2}$ versus $B_{\mathrm{a}}$ and $\Gamma_{\mathrm{m, tr}} = Q_{\mathrm{m}}/B_{\mathrm{a, tr}}^{2}$ versus $B_{\mathrm{a, tr}}$ at 77 K and 72.73 Hz for different field angles and values of $i$. Here, $B_{\mathrm{a, tr}} = B_{\mathrm{a}}\cos\alpha$ is the amplitude of the transverse component of the applied field. The simulations agree well with the measurements. The peak of the $\Gamma_{\mathrm{m}}$ curve corresponds to the effective penetration field ($B_{\mathrm{eff, p}}$) [65]. Figures 5(a)–(f) show that $Q_{\mathrm{m_WHF}}$ remains higher than $Q_{\mathrm{m_WOHF}}$ at all field angles because the HF core enhances $|B_{\mathrm{perp}}|$ on the coil surface. For DPC_WHF, $Q_{\mathrm{m_SC}}$ is the dominant component of $Q_{\mathrm{m_WHF}}$ over most of the investigated range, although $Q_{\mathrm{HF}}$ can become comparable at the lowest field and largest angle, where $B_{\mathrm{a, tr}}$ is very small. As $\alpha$ increases, both $\Gamma_{\mathrm{m_WOHF}}$ and $\Gamma_{\mathrm{m_WHF}}$ decrease, and their peaks shift to higher $B_{\mathrm{a}}$. The $\Gamma_{\mathrm{m_SC}}$ curves are more closely spaced than the corresponding $\Gamma_{\mathrm{m_WOHF}}$ curves, indicating that the HF core weakens the angular dependence of magnetization loss, because it maintains a relatively high $|B_{\mathrm{perp}}|$ even at large $\alpha$.

Figures 5(g)–(i) replot the results against $B_{\mathrm{a, tr}}$ to investigate the effect of the transverse field on the magnetization loss. For DPC_WOHF, the $\Gamma_{\mathrm{m, tr_WOHF}}$ curves at different field angles for $i = 0$ and 0.5 nearly collapse, indicating that $Q_{\mathrm{m_WOHF}}$ is governed by $B_{\mathrm{a, tr}}$. This is because $B_{\mathrm{a, tr}}$ has a local component normal to the tape surface that primarily causes the magnetization loss. As shown in figure 5(i), at $i = 0.9$

and high $B_{a, tr}$, the $\Gamma_{m, tr}$ curves of both DPCs decrease as $\alpha$ increases after the onset of flux-flow resistance. Before the onset of flux-flow resistance, the dependence of $\Gamma_{m, tr_SC}$ on $B_{a, tr}$ for DPC_WHF exhibits more complex behavior. Below $B_{eff, p, tr_WHF}$ ($B_{eff, p, tr} = B_{eff, p}\cos\alpha$), $\Gamma_{m, tr_SC}$ increases markedly with $\alpha$; however, above $B_{eff, p, tr_WHF}$, the curves at different field angles converge.

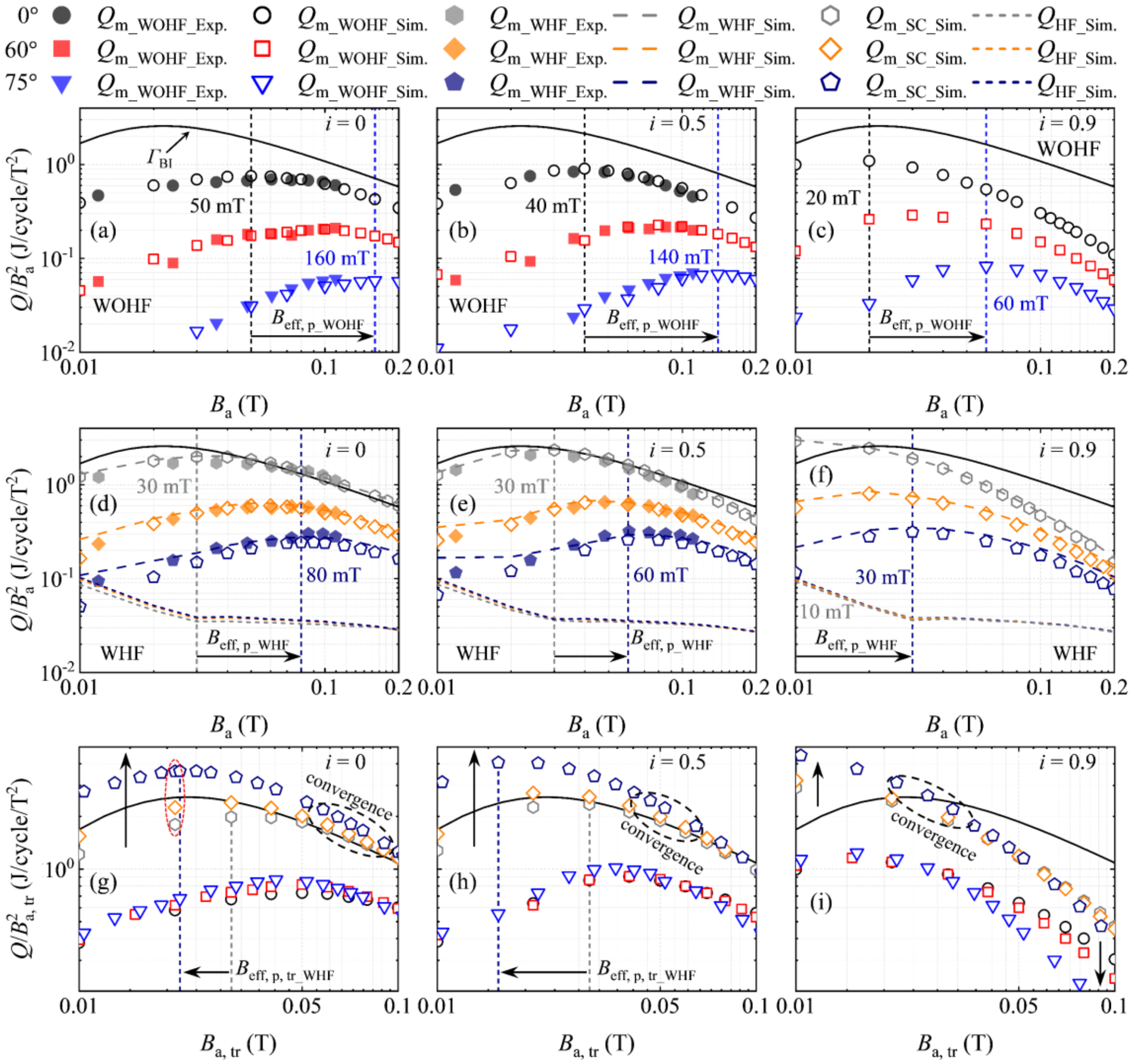

**Figure 5.** Normalized magnetization loss of the DPCs with and without the HF core at 77 K and 72.73 Hz under different field angles for $i = 0$, 0.5, and 0.9: (a)–(f) $Q/B_a^2$ as a function of $B_a$; (g)–(i) $Q/B_{a, tr}^2$ as a function of $B_{a, tr}$.

To explain the increase in $\Gamma_{m, tr_SC}$ with $\alpha$ when $B_{a, tr} < B_{eff, p, tr_WHF}$ (the red circle in figure 5(g)), figure 6 compares the $|B_{perp}|$ and normalized azimuthal current density ($J_{phi}/J_c$) distributions of DPC_WHF at $t = 1.25/f$, $i = 0$, and $B_{a, tr} = 20$ mT for $\alpha = 0°$ and 75°. At $\alpha = 0°$, magnetic flux penetrates from the tape edges, but the saturated regions ($|J_{phi}/J_c| > 1$) that dominate the magnetization loss do not reach the tape center, leaving flux-free regions visible in the *ZY*-plane view.

At fixed $B_{a, tr}$, increasing $\alpha$ from 0° to 75° introduces an axial field component. As illustrated in figure 4(b), the HF core deflects this axial flux and generates an additional local field perpendicular to the coil surface, denoted by $\Delta B_{core, \perp}$. $\Delta B_{core, \perp}$ is approximately circumferentially uniform but opposite in direction at the upper and lower DPC ends. Depending on position, $\Delta B_{core, \perp}$ nearly equally enhances or reduces $|B_{perp}|$ in the regions already penetrated at $\alpha = 0°$, forming the “Enhancement” and “Reduction” regions in figure 6(b) and causing an asymmetric redistribution of $J_{phi}/J_c$ (figure 6(d)). For a partially penetrated thin strip, magnetization loss is a convex function of the perpendicular-field amplitude [63, 66]. Under the local thin-strip approximation, the magnetization loss of the DPC can be regarded as the integral over local tape segments along the winding. Because corresponding tape segments at the upper and lower ends of the DPC have approximately symmetric perpendicular fields and penetration states at $\alpha = 0°$, this convexity makes the loss increment in the “Enhancement” region greater than the loss reduction in the “Reduction” region. Furthermore, $\Delta B_{\mathrm{core},\perp}$ drives flux penetration into the flux-free regions present at $\alpha = 0°$, as highlighted by the red boxes in figures 6(b) and (d), generating additional magnetization loss.

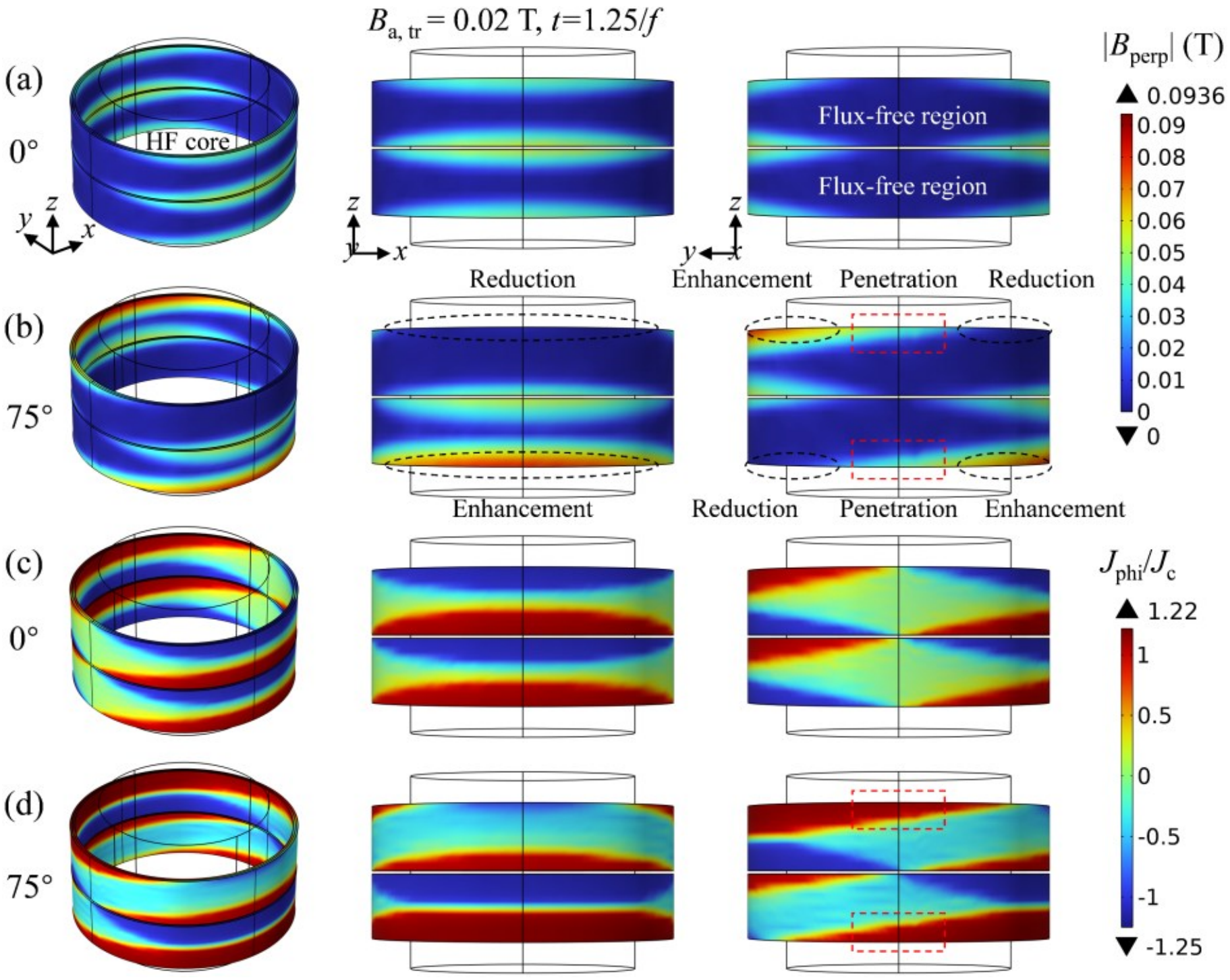

**Figure 6.** Distributions of $|B_{\mathrm{perp}}|$ and normalized azimuthal current density ($J_{\mathrm{phi}}/J_{\mathrm{c}}$) for DPC_WHF at $i = 0$, $B_{\mathrm{a, tr}} = 20$ mT and $t = 1.25/f$: (a) $|B_{\mathrm{perp}}|$ and (c) $J_{\mathrm{phi}}/J_{\mathrm{c}}$ at $\alpha = 0°$; (b) $|B_{\mathrm{perp}}|$ and (d) $J_{\mathrm{phi}}/J_{\mathrm{c}}$ at $\alpha = 75°$. Both *ZX*- and *ZY*-plane views are shown for each case.

To explain why the $\Gamma_{\mathrm{m, tr_SC}}$ curves for different $\alpha$ converge when $B_{\mathrm{a, tr}} > B_{\mathrm{eff, p, tr_WHF}}$ (figure 5(g)), figure 7 compares the $|B_{\mathrm{perp}}|$ and $J_{\mathrm{phi}}/J_{\mathrm{c}}$ distributions of DPC_WHF at $t = 1.25/f$, $i = 0$, and $B_{\mathrm{a, tr}} = 0.1$ T for $\alpha = 0°$ and 75°. Unlike the low-field case, at $\alpha = 0°$, magnetic flux penetrates almost the entire tape width in the *ZX*-plane view and the saturated regions reach the tape center; only a small flux-free region remains in the *ZY*-plane view.

Increasing $\alpha$ to 75° at fixed $B_{\mathrm{a, tr}}$ causes the HF-core-induced $\Delta B_{\mathrm{core},\perp}$ to nearly equally enhance or reduce the $|B_{\mathrm{perp}}|$ at corresponding positions within the regions already penetrated at $\alpha = 0°$, forming the “Enhancement” and “Reduction” regions in figure 7(b). As a thin strip approaches full penetration at high fields, its magnetization loss approaches a linear dependence on the perpendicular-field amplitude [63, 66]. Since the corresponding tape segments at the upper and lower ends of the DPC have approximately symmetric perpendicular fields and penetration states at $\alpha = 0°$, the loss increment in the “Enhancement” region and the loss reduction in the “Reduction” region are comparable and largely offset each other. Meanwhile, comparison of figures 7(c) and (d) likewise shows little net change in the overall area of the corresponding saturated regions; the shielding current is mainly redistributed asymmetrically.

Furthermore, $\Delta B_{\text{core}, \perp}$ drives flux penetration into the residual flux-free region present at $\alpha = 0°$, as highlighted by the red boxes in figures 7(b) and (d), but the affected area and additional loss are limited. Consequently, the $\Gamma_{\text{m, tr_SC}}$ curves in figure 5(g) rise slightly with $\alpha$ but converge overall.

Figures 6 and 7 use $i = 0$ to isolate the shielding-current response. At $i \neq 0$, the HF-core-induced field redistribution still acts on the shielding-current regions and shapes the low-field increase and the high-field convergence of $\Gamma_{\text{m, tr_SC}}$ before the onset of flux-flow resistance, as shown in figures 5(h) and (i).

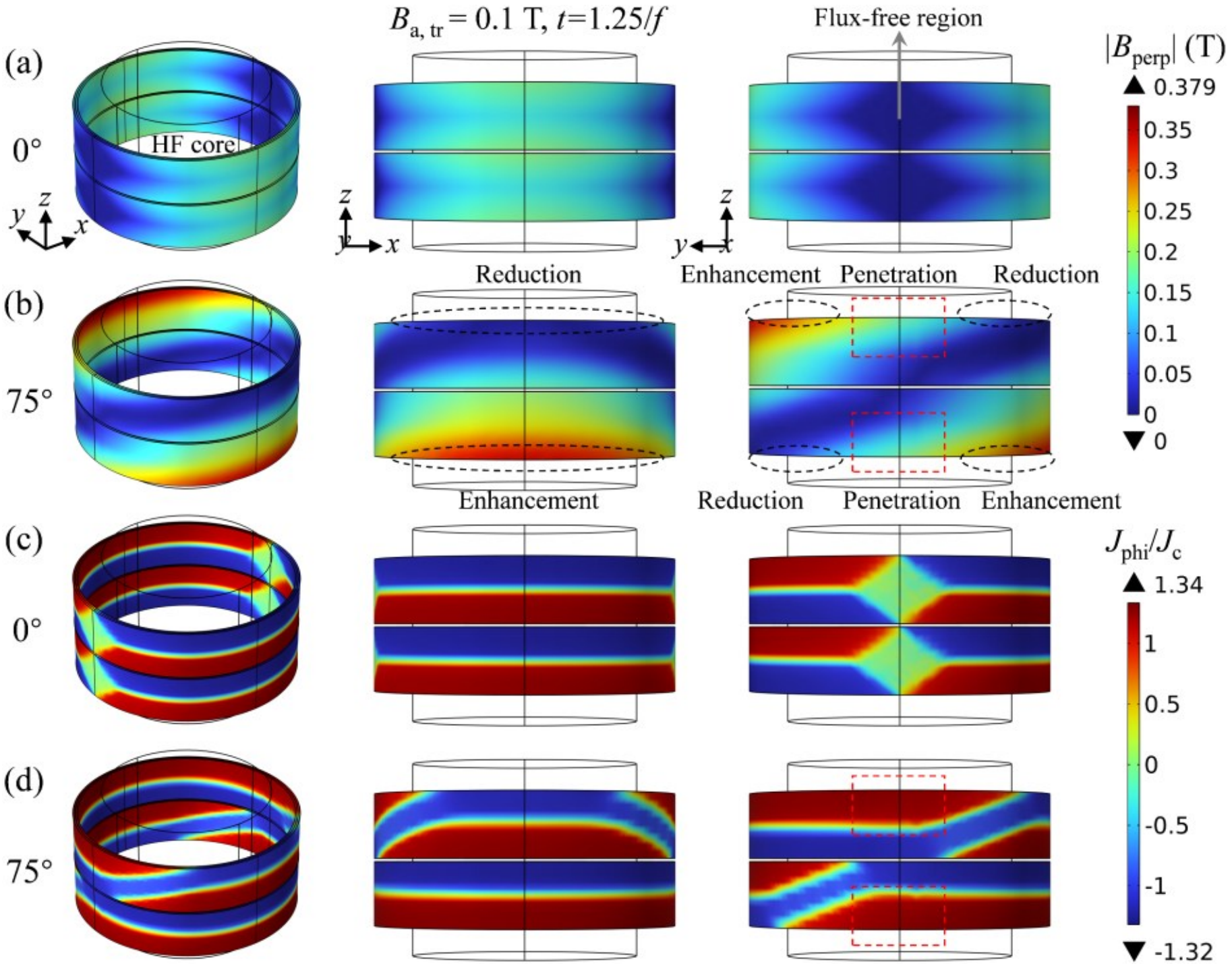

**Figure 7.** Distributions of $|B_{\text{perp}}|$ and normalized azimuthal current density ($J_{\text{phi}}/J_{\text{c}}$) for DPC_WHF at $i = 0$, $B_{\text{a, tr}} = 100$ mT and $t = 1.25/f$: (a) $|B_{\text{perp}}|$ and (c) $J_{\text{phi}}/J_{\text{c}}$ at $\alpha = 0°$; (b) $|B_{\text{perp}}|$ and (d) $J_{\text{phi}}/J_{\text{c}}$ at $\alpha = 75°$. Both *ZX*- and *ZY*-plane views are shown for each case.

## *4.2. Dynamic resistance*

### *4.2.1. Dynamic resistance under transverse fields*

Equations (7) and (8) give the analytical threshold field ($B_{\text{th}}$) of a single tape for $i < 0.2$ and $i \geq 0.2$, respectively, while equation (9) provides the corresponding dynamic resistance ($R_{\text{dyn}}$) [56]. Here, $I_{\text{c0}}$, $w$, $t$, and $L$ denote the self-field critical current, half width of the tape, half thickness of the superconducting layer, and tape length, respectively.

$$B_{\text{th1}} = \frac{\mu_0 J_{\text{c0}} t}{2\pi} \left[ \frac{1}{i} \ln\left(\frac{1+i}{1-i}\right) + \ln\left(\frac{1-i^2}{4i^2}\right) \right], \tag{7}$$

$$B_{\text{th2}} = \frac{4.9284 \mu_0 J_{\text{c0}} t}{\pi} (1-i) = \frac{1.2321 \mu_0 (I_{\text{c0}} - I_{\text{dc}})}{\pi w}, \tag{8}$$

$$\frac{R_{\text{dyn}}}{fL} = \frac{4w}{I_{\text{c0}}} (B_{\text{a}} - B_{\text{th}}). \tag{9}$$

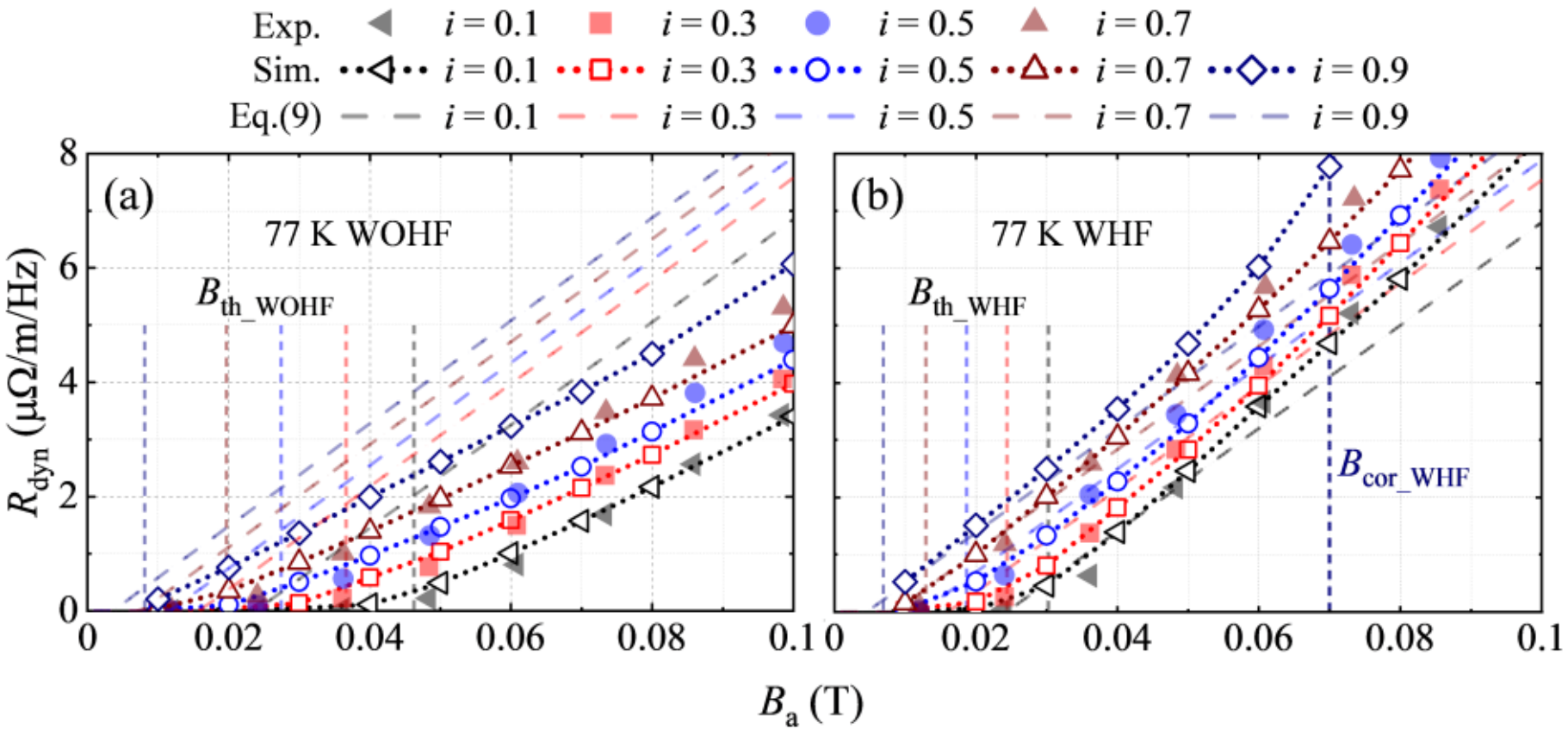

**Figure 8**. Dynamic resistance of DPC_WOHF and DPC_WHF versus $B_a$ at 77 K for $i$ = 0.1–0.9, with $\alpha = 0°$ and $f$ = 72.73 Hz.

Figure 8 shows the dynamic resistances of DPC_WOHF and DPC_WHF ($R_{dyn_WOHF}$ and $R_{dyn_WHF}$) at $\alpha = 0°$ for 77 K, alongside the analytical result of a single tape ($R_{dyn_CC}$) from equation (9) for reference. The simulated and experimental results show good agreement. The threshold fields of both DPCs are obtained from the $B_a$-axis intercepts of linear-region fits to their $R_{dyn}$–$B_a$ curves and remain above the corresponding analytical single-tape values because of coil shielding. For DPC_WOHF, both $R_{dyn_WOHF}$ and its linear-region slope remain lower than $R_{dyn_CC}$, because the cylindrical geometry reduces $|B_{perp}|$ over much of the winding.

For DPC_WHF, the HF core concentrates magnetic flux and enhances $|B_{perp}|$ on the coil surface. Thus, at a given $i$, $B_{th_WHF} < B_{th_WOHF}$ and, above the threshold field, $R_{dyn_WHF} > R_{dyn_WOHF}$. At low $B_a$ and $i$, $R_{dyn_WHF}$ is slightly lower than $R_{dyn_CC}$ due to the shielding effect. As $B_a$ and $i$ increase, however, the field enhancement and the reduction in $J_c$ cause $R_{dyn_WHF}$ to rise more steeply and eventually exceed $R_{dyn_CC}$. At 77 K and $i$ = 0.9, a nonlinear transition into the flux-flow region begins at the corner field $B_{cor_WHF}$ = 70 mT. Here, $B_{cor}$ is the $B_a$ value at which $\mathrm{d}R_{dyn}/\mathrm{d}B_a$ exceeds the preceding linear-region slope by 10% [67]. The corresponding simulated 65 K results are presented in figures C2(a) and (b). These results provide the basis for the temperature scaling examined in section 4.5.

### *4.2.2. Angular dependence of dynamic resistance*

Figure 9 presents $R_{dyn_WOHF}$ and $R_{dyn_WHF}$ as functions of $B_a$ and $B_{a, tr} = B_a\cos\alpha$ at 77 K for $i$ = 0.5 and 0.9. The simulations agree well with the measurements at $i$ = 0.5 for $\alpha$ = 0°–75°, and the color-matched vertical dotted lines indicate $B_{th}$ in figures 9(a)–(d) and $B_{th, tr} = B_{th}\cos\alpha$ in figures 9(e)–(h). For a given $B_a$, $R_{dyn}$ decreases with increasing $\alpha$, while $B_{th}$ shifts to higher $B_a$, mainly because $B_{a, tr}$ decreases. Over $\alpha$ = 0°–75°, $B_{th_WHF} < B_{th_WOHF}$ and $R_{dyn_WHF} > R_{dyn_WOHF}$, owing to the flux-concentration effect of the HF core. At $\alpha$ = 90°, the simulations show non-negligible $R_{dyn_WHF}$ at both load ratios even though $B_{a, tr} = 0$, because the HF core deflects axial flux and generates local $|B_{perp}|$ on the coil surface, as shown in figure 4(b). At $i$ = 0.9, both DPCs exhibit flux-flow resistance above $B_{cor}$; the HF-core field enhancement results in $B_{cor_WHF} < B_{cor_WOHF}$, whereas both corner fields shift to higher $B_a$ with increasing $\alpha$, consistent with the fixed-$B_a$ angular dependence of $J_c$ in figure B2(a) [25].

When replotted against $B_{a, tr}$ (figures 9(e)–(h)), $R_{dyn}$ increases with $\alpha$ at a fixed $B_{a, tr}$ for both DPCs, demonstrating that $R_{dyn}$ is not governed by $B_{a, tr}$ alone. $B_{th, tr}$ is nearly independent of $\alpha$ at $i$ = 0.9, but decreases more clearly at $i$ = 0.5 once $\alpha$ > 45°; $B_{cor, tr} = B_{cor}\cos\alpha$ likewise shifts to lower values with increasing $\alpha$. For DPC_WOHF, these trends mainly arise because the increasing axial field component at fixed $B_{a,\,tr}$ reduces $J_c$ through the $J_c(B, \theta)$ dependence, consistent with the single-tape behavior shown in figure B2(b) [25]. For DPC_WHF, these angular trends are also affected by the HF-core-induced deflection of the axial magnetic flux.

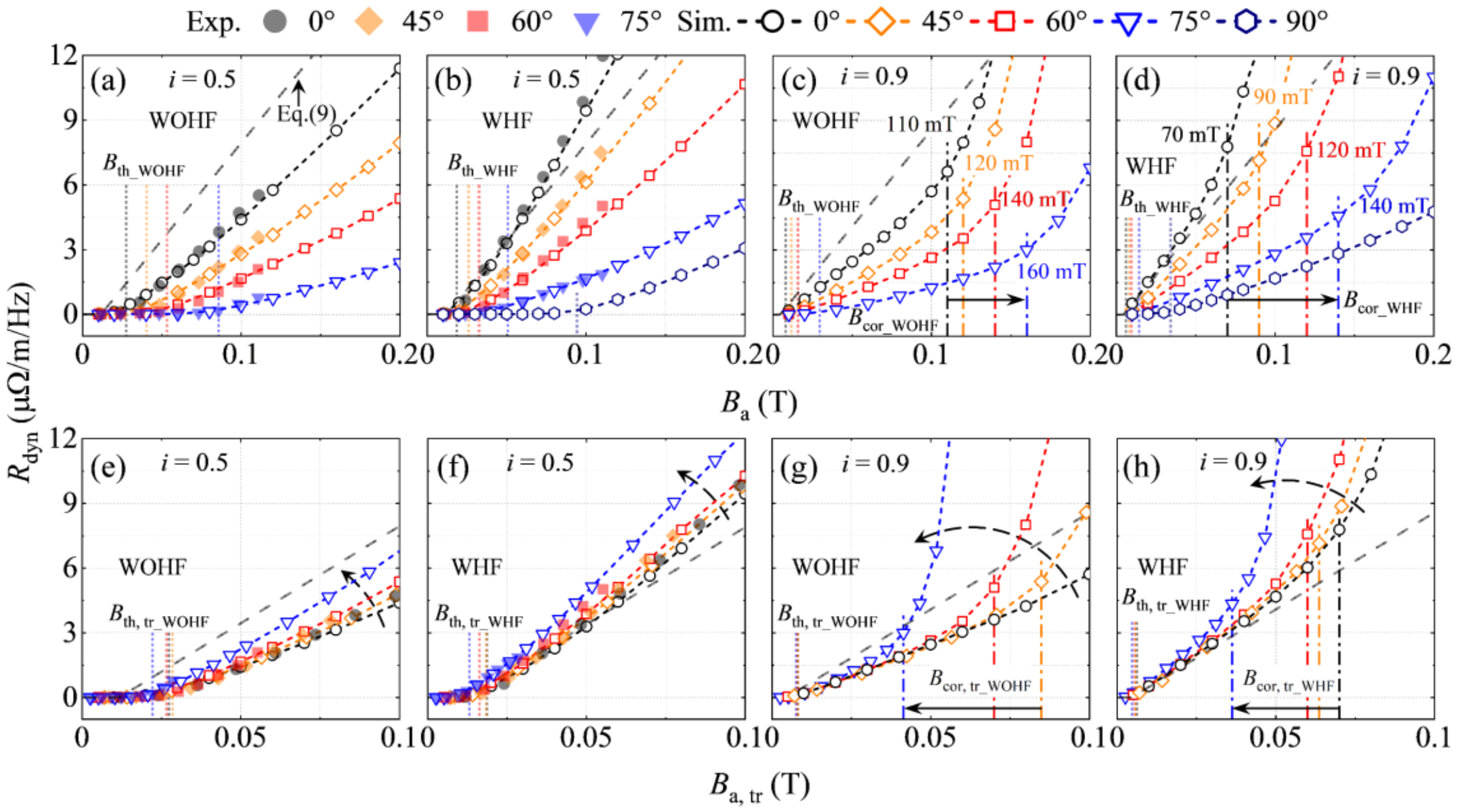

**Figure 9**. Dynamic resistance of DPC_WOHF and DPC_WHF versus $B_a$ and its transverse component, $B_{a,\,tr}$, at various field angles for $i = 0.5$ and 0.9 at 77 K and 72.73 Hz.

To clarify the mechanisms underlying the increase in $R_{dyn}$ with increasing $\alpha$ at fixed $B_{a,\,tr}$ in figures 9(e) and (f), figure 10 presents the $J_{phi}/J_c$ distributions of both DPCs at the positive and negative peaks of the applied field ($t = 4.25/f$ and $4.75/f$) for $\alpha = 0°$ and $75°$, with $i = 0.5$ and $B_{a,\,tr} = 100$ mT. The 3D views show the overall current redistribution, while the *ZY* and *ZX* sections correspond to positions where the transverse applied-field component is locally perpendicular and nearly parallel to the tape surface, respectively. In the *ZY* section of DPC_WOHF at $\alpha = 0°$ (figure 10(a)), a subcritical current-reversal zone ($|J_{phi}/J_c| < 1$) separates the positive saturated composite-current region ($J_{phi}/J_c \geq 1$) from the negative saturated shielding-current region ($J_{phi}/J_c \leq -1$). The region bounded by the two positions of the interface between the positive saturated region and the current-reversal zone at the two field peaks represents the flux-traversing region associated with $R_{dyn}$ [10] and is termed the dynamic region.

For DPC_WOHF, increasing $\alpha$ from 0° to 75° at fixed $B_{a,\,tr}$ introduces an axial field component parallel to the wide face of the tape, reducing $J_c$ due to the $J_c(B, \theta)$ dependence [25] (figure B2(b)). Consequently, the negative saturated shielding-current region contracts circumferentially, while the dynamic region in the *ZY* cross-section expands markedly, as compared in figures 10(a) and (b), explaining the increase in $R_{dyn_WOHF}$ with $\alpha$ in figure 9(e). Furthermore, in the *ZX* cross-section, this $J_c$ reduction drives the initially subcritical transport-current region closer to saturation.

For DPC_WHF at $\alpha = 0°$ (figure 10(c)), the $J_{phi}/J_c$ distribution is qualitatively similar to that of DPC_WOHF. At $\alpha = 75°$ (figure 10(d)), as discussed in section 4.1.2, the HF core deflects the axial magnetic flux, generating an additional local normal field, $\Delta B_{core,\,\perp}$, in opposite directions near the upper and lower ends of the DPC, thereby producing pronounced 3D current redistribution. In the *ZY* cross-section (figure 10(d)), relative to the $\alpha = 0°$ state, $\Delta B_{core,\,\perp}$ weakens the normal field at the upper end but enhances it at the lower end, causing the dynamic region to shrink at the upper end but expand it at the lower end. Although the normal-field changes at the two ends are comparable in magnitude, the changes in the dynamic region are asymmetric because of the $J_c(B, \theta)$ dependence: at the upper end, the reduced normal field tends to increase $J_c$, whereas the added axial field tends to reduce it (figure B2(b)), causing the two effects to compete. At the lower end, both the enhanced normal field and the axial field tend to reduce $J_c$. Therefore, the expansion at the lower end exceeds the shrinkage at the upper end. Meanwhile, in the *ZX* cross-section, $\Delta B_{\text{core}, \perp}$ drives flux through areas that were originally subcritical at $\alpha = 0°$, forming new dynamic regions. These effects collectively lead to a net expansion of the flux-traversing region, explaining the increase in $R_{\text{dyn_WHF}}$ with increasing $\alpha$ in figure 9(f).

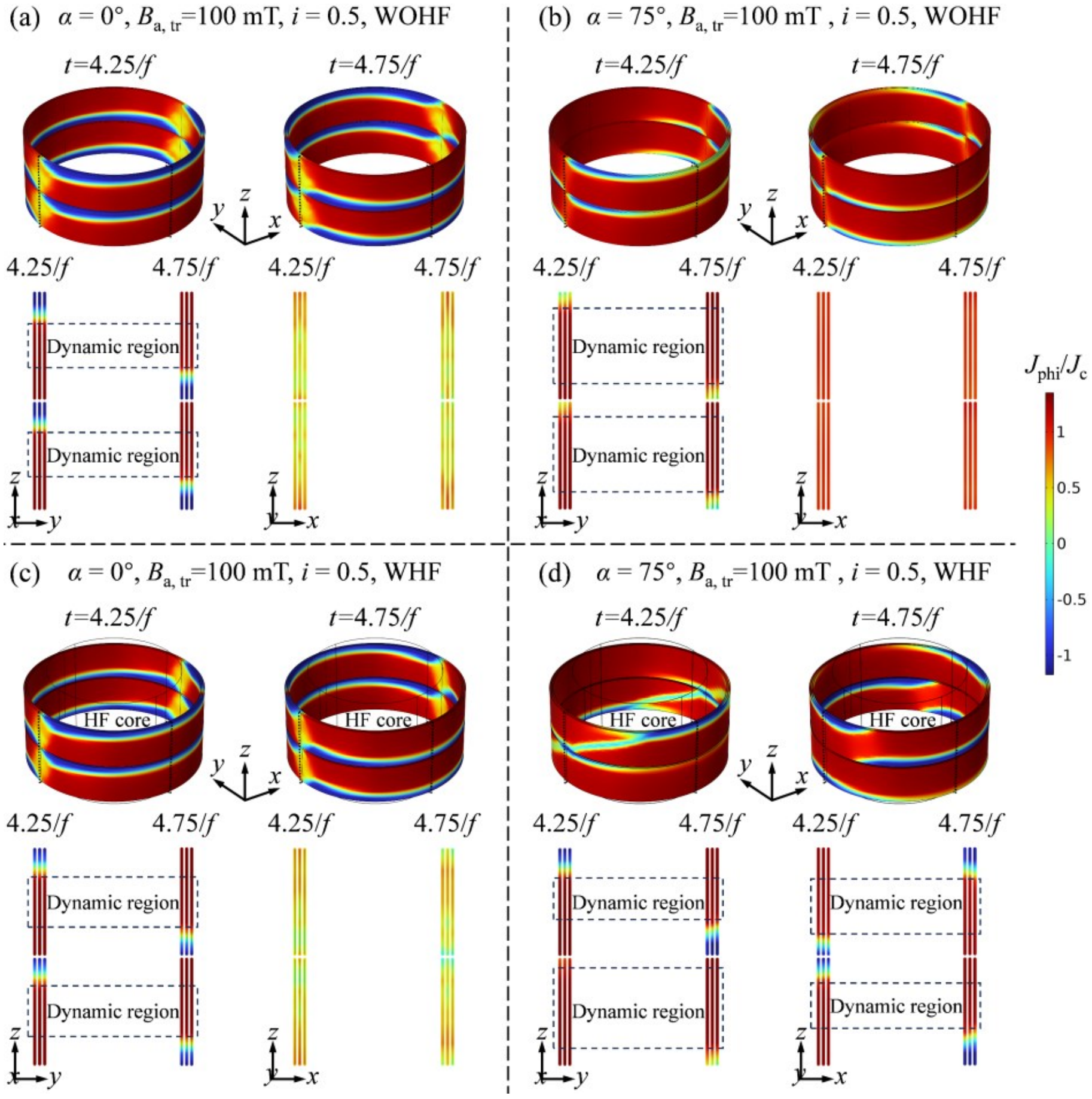

**Figure 10.** Distributions of $J_{\text{phi}}/J_c$ for both DPCs at the positive and negative peaks of the applied field for $\alpha = 0°$ and 75°, $i = 0.5$ and $B_{\text{a, tr}} = 100$ mT. Cross-sectional views in the *ZY* and *ZX* planes are also presented. (a) and (b) DPC_WOHF; (c) and (d) DPC_WHF.

## *4.3. Total loss*

### *4.3.1. Total loss under transverse fields*

Figure 11 shows the normalized total loss, $\Gamma_{\text{tot}} = Q_{\text{tot}}/B_a^2$, of DPC_WOHF and DPC_WHF as a function of $B_a$ at 77 K under the transverse field ($\alpha = 0°$). For DPC_WHF, $Q_{\text{tot_WHF}}$ is governed primarily by $Q_{\text{SC}}$, with $Q_{\text{HF}}$ more than one order of magnitude smaller. For both DPCs, $\Gamma_{\text{tot}}$ varies only slightly with $i$ for $i \leq 0.3$, but increases markedly with $i$ for $i \geq 0.5$. This increase is associated mainly with the magnetization loss enhanced by the transport current at low $B_a$, and the growing contribution of dynamic loss at higher $B_a$. At a given $i$, $\Gamma_{\text{tot_WHF}}$ remains consistently higher than $\Gamma_{\text{tot_WOHF}}$ because the magnetic flux concentration induced by the HF core enhances both magnetization loss and dynamic resistance. At $i = 0.9$, DPC_WHF exhibits a “lift-off” behavior at high $B_a$, consistent with the flux-flow resistance above $B_{cor_WHF}$ in figure 8(b). The corresponding simulated 65 K results are presented in figures C2(c) and (d). These results provide the basis for the temperature scaling examined in section 4.5.

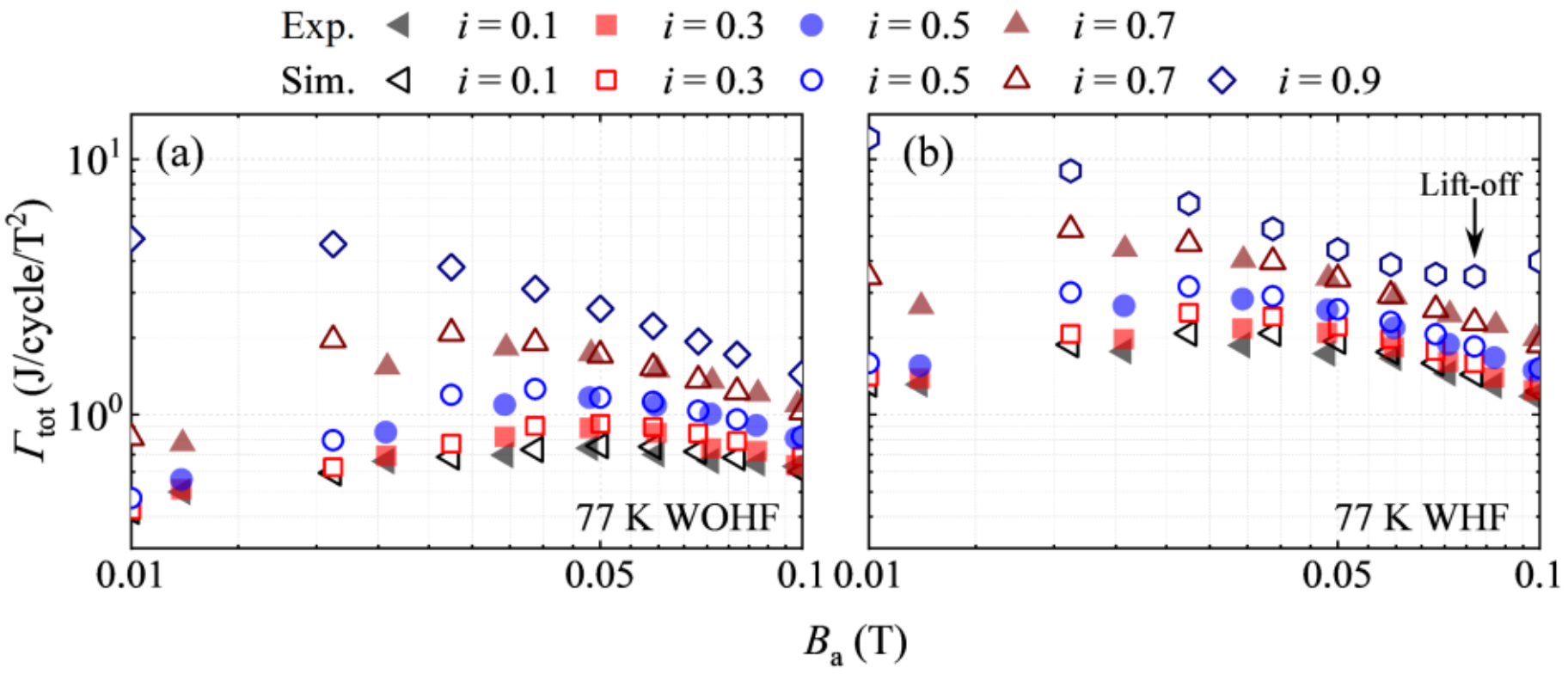

**Figure 11.** Normalized total loss ($\Gamma_{tot} = Q_{tot}/B_a^2$) as a function of $B_a$ for various $i$ at 77 K and 72.73 Hz with $\alpha = 0°$. (a) DPC_WOHF; (b) DPC_WHF.

### *4.3.2. Angular dependence of total loss*

Figure 12 shows $\Gamma_{tot}$ ($Q_{tot}/B_a^2$) versus $B_a$ and the total loss factor ($\Gamma_{tot, tr} = Q_{tot}/B_{a, tr}^2$) versus $B_{a, tr}$ for both DPCs at 77 K over $\alpha = 0°–75°$. At $i = 0.5$, the simulated and experimental results agree well. As shown in figures 12(a)–(d), $\Gamma_{tot}$ for both DPCs decreases with increasing $\alpha$. However, the $\Gamma_{tot_WHF}$ curves are more closely spaced with a weaker angular dependence; this is primarily because the HF core maintains a relatively high $|B_{perp}|$ on the coil surface even at large $\alpha$. At $i = 0.9$, the “lift-off” first occurs at $\alpha = 0°$, and its onset shifts to higher $B_a$ with increasing $\alpha$, consistent with $B_{cor}$ in figures 9(c) and (d).

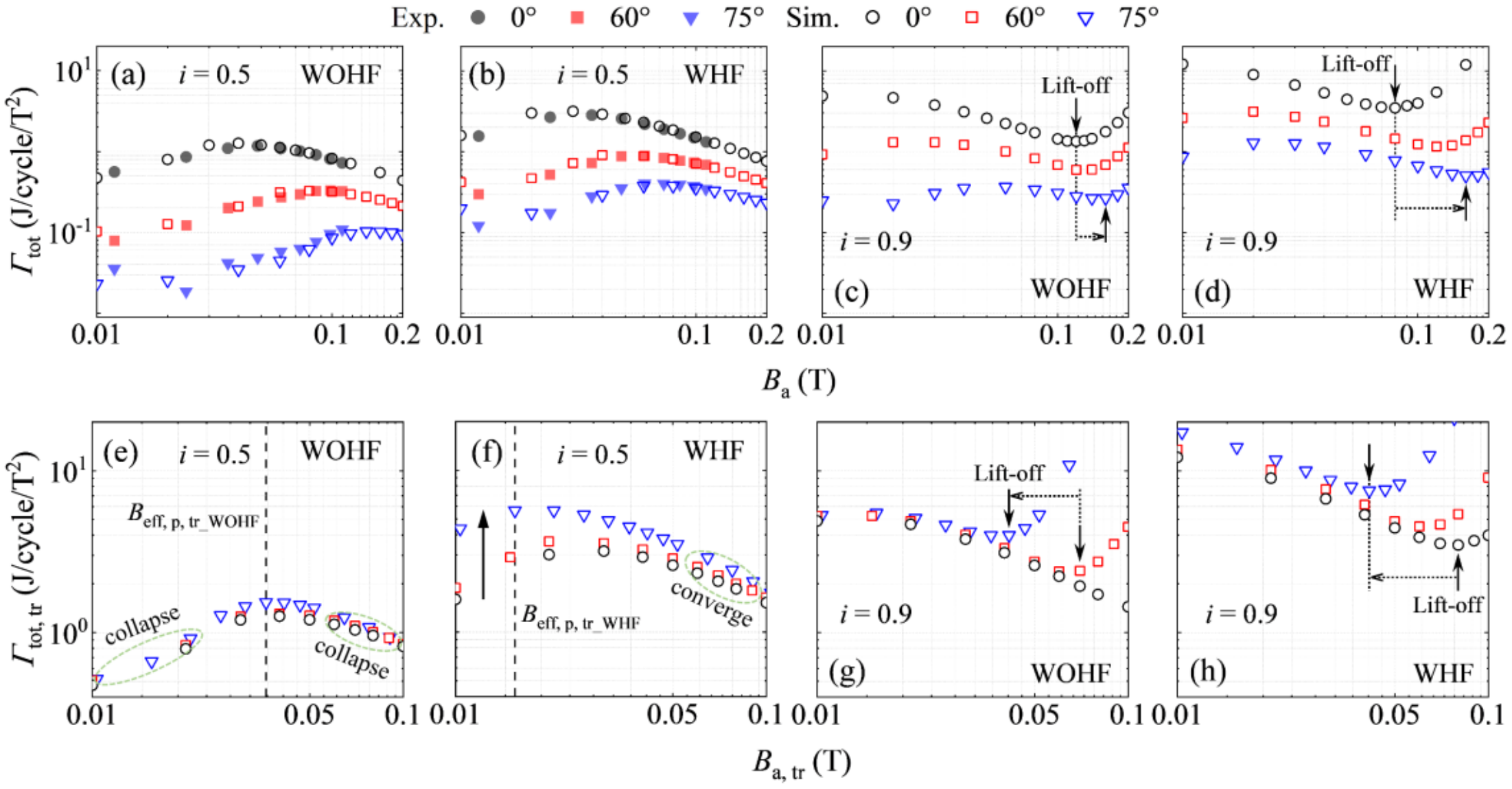

**Figure 12.** $\Gamma_{tot}$ as a function of $B_a$ and the total loss factor ($\Gamma_{tot, tr} = Q_{tot}/B_{a, tr}^2$) as a function of $B_{a, tr}$ for DPC_WOHF and DPC_WHF at 77 K and 72.73 Hz for $i = 0.5$ and 0.9 across $\alpha = 0°–75°$.

Figures 12(e)–(h) show the variation of $\Gamma_{tot, tr}$ with $B_{a, tr}$. For $i = 0.5$ and $B_{a, tr} < B_{eff, p, tr}$, $Q_m$ dominates $Q_{tot}$. Under these conditions, the $\Gamma_{tot, tr_WOHF}$ curves at different $\alpha$ collapse, whereas $\Gamma_{tot, tr, WHF}$ increases with $\alpha$; these behaviors are consistent with the respective magnetization loss characteristics of the two DPCs (figure 5(h)). When $B_{a, tr} > B_{eff, p, tr}$, $Q_m$ and $Q_d$ jointly influence $Q_{tot}$. For DPC_WOHF, the decrease in $Q_m$ as $\alpha$ increases (figure 5(h)) counteracts the increase in $R_{dyn}$ (figure 9(e)), causing the $\Gamma_{tot, tr_WOHF}$

curves to collapse. For DPC_WHF, the $Q_m$ curves tend to converge (figure 5(h)) while $R_{dyn}$ increases with $\alpha$ (figure 9(f)); the superposition of these two effects causes the $\Gamma_{tot,\,tr_WHF}$ curves to converge but retain a slight separation. Governed by the joint influence of the two loss components, at $i = 0.9$ and prior to “lift-off”, the $\Gamma_{tot,\,tr_WOHF}$ curves still collapse, whereas the $\Gamma_{tot,\,tr_WHF}$ curves rise slightly as $\alpha$ increases. Furthermore, the “lift-off” onset in figures 12(g) and (h) shifts to lower $B_{a,\,tr}$ with increasing $\alpha$, consistent with the $B_{cor,\,tr}$ trend in figures 9(g) and (h).

## *4.4. Loss characteristics in compact and 20-turn DPC configurations*

### *4.4.1. Loss components under compact HF-core coupling*

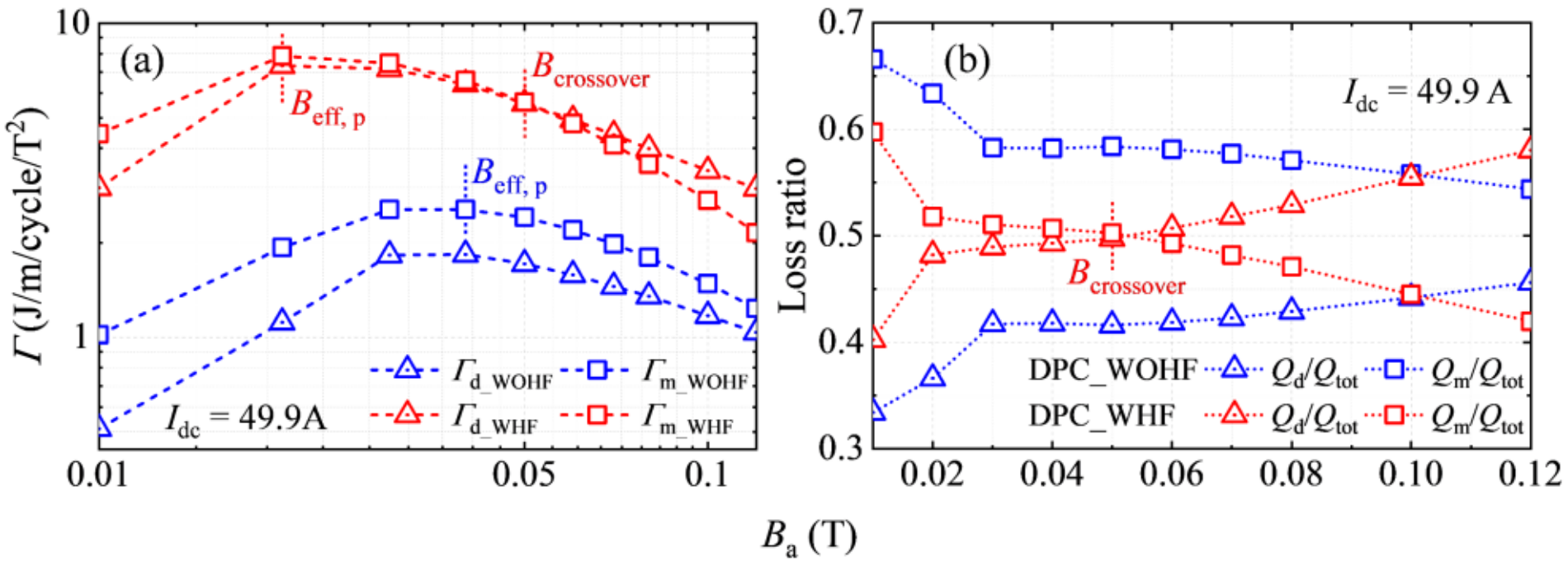

**Figure 13.** Comparison of loss components for the two DPCs at 77 K, $f = 72.73$ Hz, and $\alpha = 0°$, with $I_{dc} = 49.9$ A and a reduced coil inner radius of 7.2 mm. (a) Normalized magnetization loss and dynamic loss; (b) loss ratios as a function of $B_a$.

In the previously analyzed configurations, the effect of the HF core on $I_{c,\,coil}$ is limited. However, in HTS coils with larger ampere-turns or compact structures, strong coupling with the ferromagnetic core can generate a larger DC bias field, thereby significantly reducing $I_{c,\,coil}$. Moreover, coils may operate at a preset transport current rather than a fixed load ratio. Based on the DPC described previously, this section reduces the core-coil spacing to 0.2 mm (inner coil radius of 7.2 mm) to highlight the extreme operating conditions of strong coil-core coupling, while all other model parameters remain unchanged. An identically sized DPC_WOHF is used for comparison. At 77 K, the $I_{c,\,coil}$ calculated using the 3D ***T-A*** model is 83.1 A for DPC_WOHF, whereas it drops to 72.3 A for DPC_WHF. The simulations are conducted at the same transport current of $I_{dc} = 49.9$ A (corresponding to load ratios of 0.60 and 0.69, respectively), $\alpha = 0°$, and $f = 72.73$ Hz. The HF-core loss is excluded from the following analysis.

Figure 13(a) compares the normalized magnetization loss $\Gamma_m$ and dynamic loss $\Gamma_d$ ($Q_d/B_a^2$), both expressed per unit tape length. When $B_a < B_{eff,\,p}$, both DPCs exhibit $Q_m > Q_d$. When $B_a > B_{eff,\,p}$, $Q_m$ remains consistently higher than $Q_d$ for DPC_WOHF; however, in DPC_WHF, $Q_d$ surpasses $Q_m$ when the magnetic field exceeds the crossover point ($B_{crossover}$). Figure 13(b) shows the corresponding crossover in the loss fractions: $Q_d/Q_{tot} > Q_m/Q_{tot}$ in DPC_WHF, whereas magnetization loss remains dominant in DPC_WOHF. This contrast reflects the impact of strong coil-core coupling: on the one hand, the HF-core-enhanced DC bias field reduces $I_{c,\,coil}$, thereby elevating the load ratio $i$ at a fixed $I_{dc}$; on the other hand, the HF-core-induced flux concentration enhances the external field experienced by the coil. This result highlights that selection of the operating current for HTS coils with ferromagnetic cores should not be driven solely by the desired magnetic field gain but should also account for the risk of dynamic loss dominance at the actual load ratio.

### *4.4.2. Loss distribution across turns in a 20-turn HF-core DPC*

To investigate the loss distribution among coil turns under ferromagnetic-core coupling, a 20-turn HF-core DPC comprising two ten-turn pancakes is analyzed. The simulation results in figure 14 compare selected turns under two representative conditions. Each turn number refers to the pair of corresponding turns at the same radial position in the two pancakes; Turns 1, 5, and 10 represent the innermost, intermediate, and outermost positions, respectively. Except for the number of turns, all other model parameters remain unchanged. At 77 K, the $I_{c,\,coil}$ of this DPC_WHF calculated using the 3D ***T-A*** model is 63.8 A, which is used to define the load ratio $i$.

Figures 14(a)–(c) correspond to $\alpha = 0°$ and $i = 0.5$, while figures 14(d)–(f) correspond to $\alpha = 90°$ and $i = 0.9$. Only the superconducting-coil loss is included (excluding the HF-core loss), and the loss quantities are expressed per unit tape length. Among the selected turns, Turn 1 consistently exhibits the highest $\Gamma_{tot}$, $\Gamma_m$, and $R_{dyn}$, as well as the lowest $B_{eff,\,p}$ and $B_{th}$, primarily because it is closest to the HF core and experiences the largest local normal field. At $B_a < B_{eff,\,p}$, the coil shielding effect influences the loss distribution: under the transverse field ($\alpha = 0°$), shielding causes $\Gamma_{tot}$ and $\Gamma_m$ of Turn 10 to exceed those of Turn 5; under the axial field ($\alpha = 90°$), shielding attenuates the normal field induced by the HF-core flux deflection, making $\Gamma_{tot}$ and $\Gamma_m$ of Turns 5 and 10 nearly comparable. When $B_a > B_{eff,\,p}$, the shielding effect weakens, and the inner turns near the HF core experience a stronger local normal field; therefore, $\Gamma_{tot}$, $\Gamma_m$, and $R_{dyn}$ all exhibit a decreasing trend from the inner to the outer turns. Furthermore, at $\alpha = 90°$ and $i = 0.9$, flux-flow resistance first appears in Turn 1; this gives it the lowest $B_{cor}$ and the earliest “lift-off” in total loss, with $B_{cor}$ showing an increasing trend toward the outer turns. These results indicate that in the design of ferromagnetic-core coils, attention should be paid to the thermal management and quench protection of the inner turns adjacent to the core.

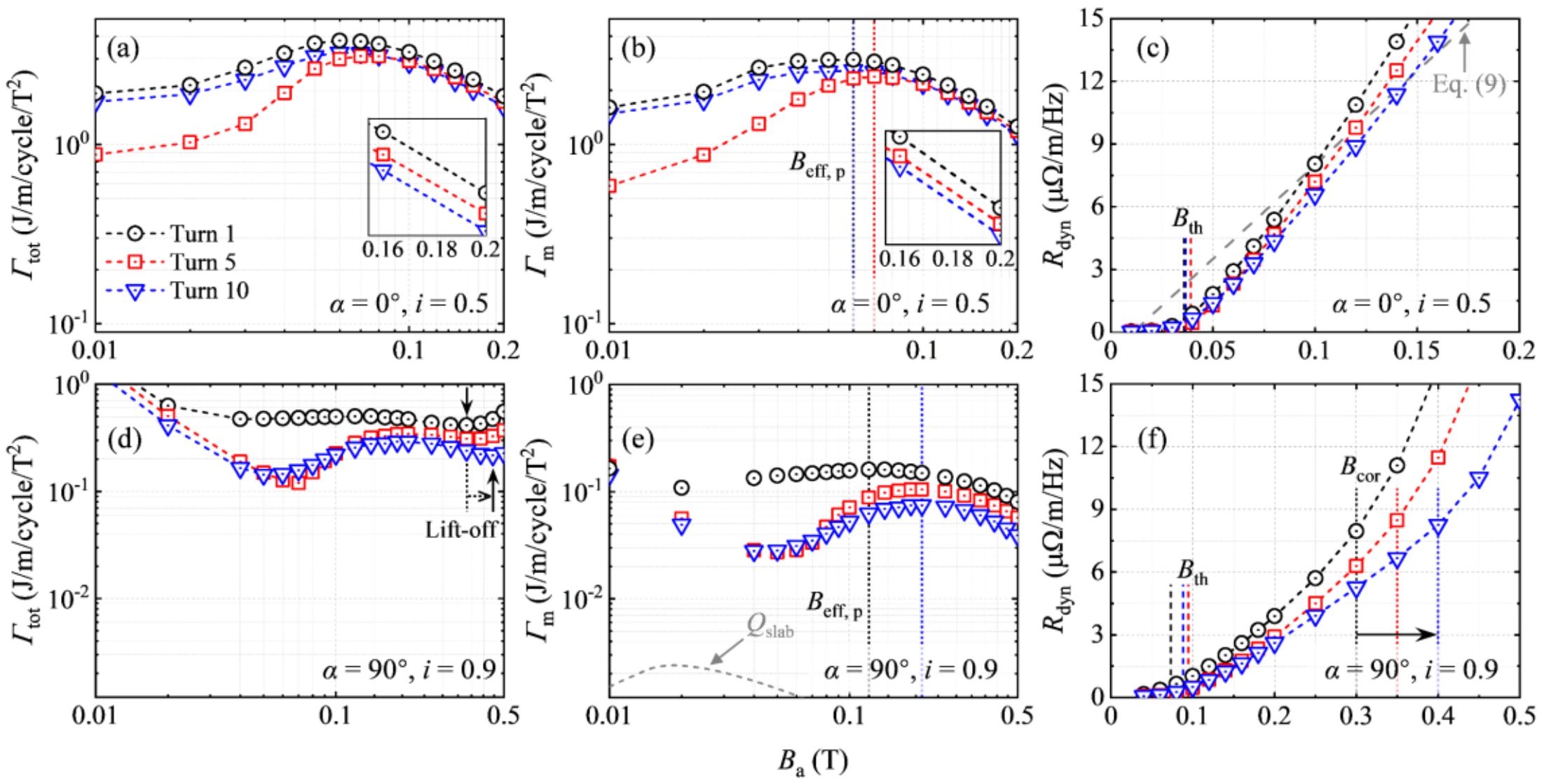

**Figure 14.** Normalized total loss, normalized magnetization loss, and dynamic resistance of Turns 1, 5, and 10 in the 20-turn DPC_WHF as functions of $B_a$ at 77 K and 72.73 Hz. (a)–(c) $i = 0.5$ and $\alpha = 0°$; (d)–(f) $i = 0.9$ and $\alpha = 90°$.

## *4.5. Temperature scaling with and without HF-core coupling*

Figure 15 examines the $I_{c,\,coil}$-based scaling of losses and dynamic resistance for the two six-turn DPCs at $i = 0.5$ under the transverse field ($\alpha = 0°$). The corresponding unscaled temperature-dependent results are summarized in Appendix C; their qualitative trends are consistent with previous work [7], in which the effects of critical-current variation and changes in magnetization- and dynamic-loss contributions were analyzed. The applied field is normalized as $\beta_{\text{coil}} = B_{\text{a}}/B_{\text{c, coil}}$, where $B_{\text{c, coil}} = \mu_0 I_{\text{c, coil}}/(2\pi w)$, with $I_{\text{c, coil}}$ being the corresponding value for each DPC at a given temperature. At fixed $i$ and $\beta_{\text{coil}}$, the 77 and 65 K curves for $Q_{\text{tot}}/I_{\text{c,coil}}^2$, $Q_{\text{m}}/I_{\text{c,coil}}^2$, $Q_{\text{d}}/I_{\text{c,coil}}^2$, and $R_{\text{dyn}}$ nearly overlap within each DPC. The inset in figure 15(b) confirms this scaling for the measured magnetization loss at $i = 0$. The $Q_{\text{d}}$ scaling becomes less consistent when $\beta_{\text{coil}} < \beta_{\text{th}}$ ($\beta_{\text{th}} = B_{\text{th}}/B_{\text{c, coil}}$) because $Q_{\text{d}}$ is sensitive to the $n$-value in the low-field region [68]. For DPC_WHF, the HF-core hysteresis contribution is included in $Q_{\text{tot}}$ and $Q_{\text{m}}$, but is too small to affect the scaling.

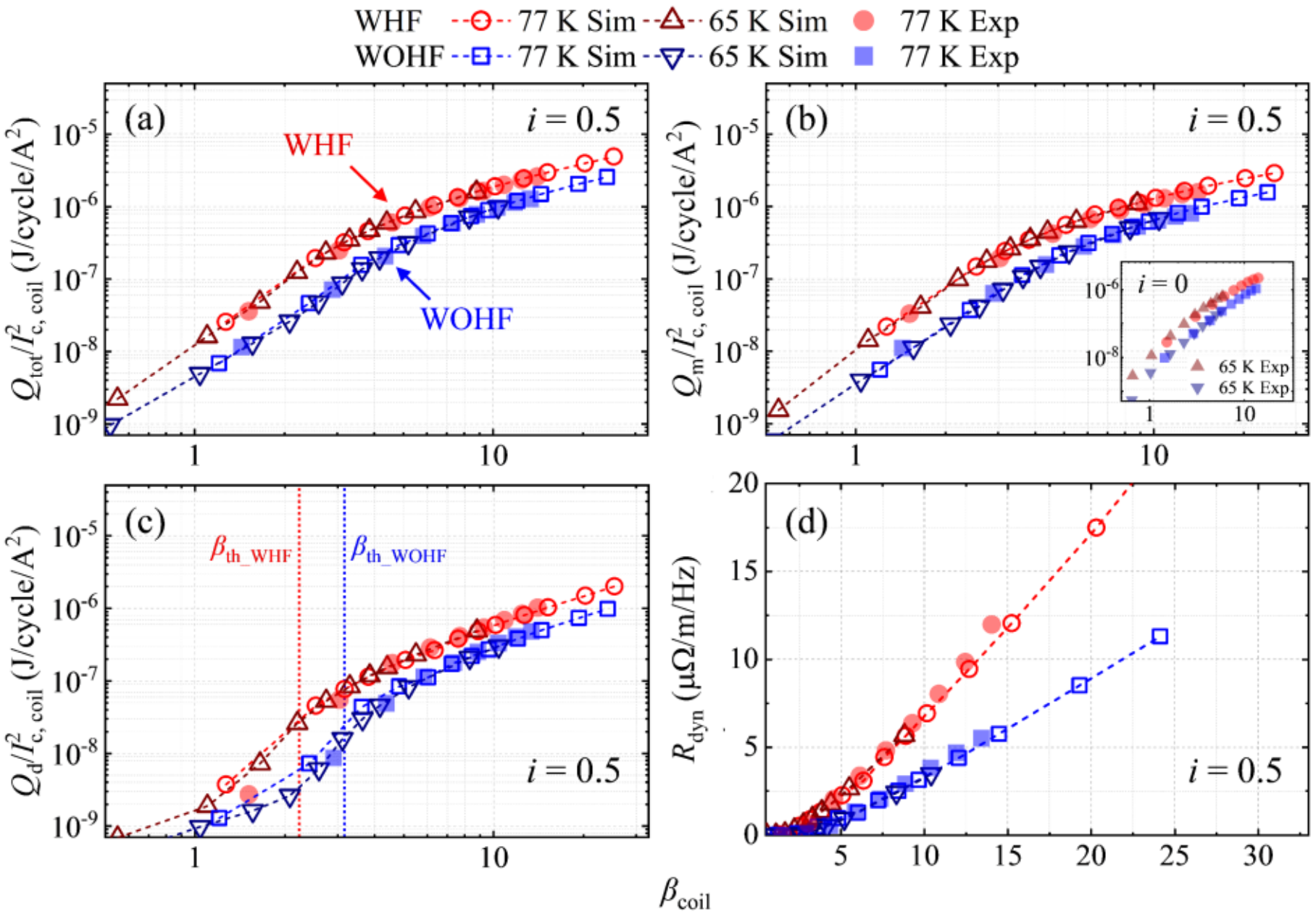

**Figure 15.** Temperature scaling of both DPCs at 77 K and 65 K for $i = 0.5$, $\alpha = 0°$ and $f = 72.73$ Hz: (a)–(c) total loss, magnetization loss and dynamic loss normalized by $I_{\text{c, coil}}^2$; (d) dynamic resistance. The inset in (b) shows measured magnetization loss at $i = 0$ for both temperatures.

The present results extend previous loss-scaling studies [16, 69, 70] to 3D DPCs under transverse fields, with and without HF-core coupling:

$$Q_x(T) \approx I_{\text{c, coil}}^2 F_x(i, \beta_{\text{coil}}) \tag{10}$$

$$R_{\text{dyn}}(T) \approx G(i, \beta_{\text{coil}}), \tag{11}$$

where $x$ = tot, m, d denotes total loss, magnetization loss, and dynamic loss, respectively. Here, $F_x$ and $G$ are scaling functions of $i$ and $\beta_{\text{coil}}$ for a given DPC. The near overlap in figure 15 indicates that these functions are approximately independent of temperature over the investigated range. The corresponding overlap for DPC_WHF further shows that the scaling based on $I_{\text{c, coil}}$ remains applicable under the transverse fields in the presence of HF-core-induced field redistribution. Accordingly, the losses and dynamic resistance at $T_1$ and $T_2$ can be related as:

$$Q_x(B_{\text{a}}, I_{\text{dc}}, T_1) \approx Q_x(B_{\text{a}}\lambda_{21}, I_{\text{dc}}\lambda_{21}, T_2)\lambda_{21}^{-2} \tag{12}$$

$$R_{\text{dyn}}(B_{\text{a}}, I_{\text{dc}}, T_1) \approx R_{\text{dyn}}(B_{\text{a}}\lambda_{21}, I_{\text{dc}}\lambda_{21}, T_2), \tag{13}$$

where $\lambda_{21} = I_{\text{c, coil}}(T_2)/I_{\text{c, coil}}(T_1)$ is the critical-current lift factor. Before flux-flow onset and, for DPC_WHF, within the range where the HF-core permeability does not vary significantly, equations (12) and (13) enable low-temperature, high-field losses and dynamic resistance to be rapidly estimated from more accessible high-temperature, low-field data for both air-core and iron-core HTS coils.

## 5. Conclusion

This study combined experiments with 3D simulations to investigate the effects of ferromagnetic-core coupling and applied field orientation on the magnetization loss, dynamic resistance, and total loss of DC-carrying REBCO DPCs. Identically sized air-core and HF-core DPCs were compared, and the simulations agreed well with the experiments. The HF core retained the main field-reshaping effects of ferromagnetic materials, while its hysteresis-loss contribution remained minimal under most conditions. The main findings are as follows:

(1) Under transverse fields, DPC_WHF exhibits higher magnetization loss, dynamic resistance, and total loss than DPC_WOHF, together with lower threshold and corner fields, because HF-core flux concentration enhances the local normal field on the coil surface. Under axial fields, flux deflection near the HF-core ends generates local normal fields, resulting in non-negligible superconducting loss and dynamic resistance. Thus, an applied field nominally parallel to the tape surface is not loss-free in ferromagnetic-core coils.

(2) For a given transverse applied-field component, the dynamic resistance of both DPCs and the low-field magnetization loss of DPC_WHF still vary markedly with field angle, demonstrating that the transverse field component alone does not govern these quantities. For DPC_WOHF, this behavior mainly arises from the $J_{\mathrm{c}}(B, \theta)$ dependence; for DPC_WHF, HF-core-induced axial-flux deflection provides an additional mechanism by generating local normal fields. The angular behavior of total loss follows that of magnetization loss at low fields; at high fields before flux-flow onset, the combined contributions of magnetization and dynamic losses make the total loss more closely governed by the transverse field component.

(3) At a fixed transport current, strong ferromagnetic core–coil coupling can drive dynamic loss above magnetization loss. This results from the HF-core-enhanced DC bias field reducing the coil critical current and thereby increasing the actual load ratio, while flux concentration simultaneously enhances the local AC field. Therefore, when selecting the operating current for ferromagnetic-core coils, attention should be paid not only to the magnetic field gain but also to the risk of dynamic-loss dominance at the actual load ratio.

(4) In the 20-turn HF-core DPC, the innermost turn exhibits the highest loss and dynamic resistance, with the earliest flux-flow onset. At high fields, loss and dynamic resistance generally decrease from the inner to the outer turns because the core-adjacent inner turns experience stronger local normal fields. The inner turns therefore constitute key local risk regions requiring particular attention to cooling and quench protection.

(5) Total loss, loss components, and dynamic resistance can be scaled across temperatures based on $I_{\mathrm{c,\ coil}}$ for both DPCs under transverse fields, indicating that the critical-current lift factor governs their cross-temperature scaling. Before the onset of flux-flow resistance and within the range where ferromagnetic-core permeability exhibits no significant variation, this scaling enables the rapid estimation of the losses and dynamic resistance of both air-core and ferromagnetic-core HTS coils across different temperatures.

Overall, the present HF-core DPC provides a controlled platform for studying field-redistribution mechanisms associated with axial ends, salient-pole edges, and near-air-gap regions of iron-core HTS magnets. The HF-core-induced flux concentration and end-region axial-flux deflection, together with the effects of the $J_c(B, \theta)$ dependence, are therefore not limited to the six-turn DPCs studied here and are expected to persist in such regions. However, the quantitative values of loss and dynamic resistance will vary with the number of turns and pancakes, as well as with the magnetic-circuit configuration. These findings provide a physical basis for loss assessment, cooling design, and quench protection of air-core and iron-core HTS magnets in applications such as superconducting motor field windings and maglev systems. Future work will extend these analyses to system-level configurations and further investigate the thermal characteristics of HTS magnets.

## Data availability statement

All data that support the findings of this study are included within the article (and any supplementary files).

## Acknowledgments

This work was supported by the National Key R&D Program of China (Grant No. 2022YFE03150202), CAS Superconducting Research Project (Project No. SCZX-0103), National Natural Science Foundation of China (Grant Nos. 52572291, 52307026, 52477022, 52172271), Shanghai Science and Technology Innovation Program (Grant No. 23511101600), the NZ Royal Society Marsden Fund (Grant No. MFP-VUW2205), and the New Zealand Ministry of Business, Innovation and Employment (MBIE) ‘Future Magnetic & Materials Technologies Platform’ under Grant RTVU2509. Wenhao Li acknowledges financial support from the China Scholarship Council (CSC) and thanks Yuhui Zhang, Alexander S. Wiseman, and Robert Munro for their technical support during the experiments.

## Conflict of interest

The authors have no conflicts to disclose.

## Appendix A. Critical current measurement for both DPCs

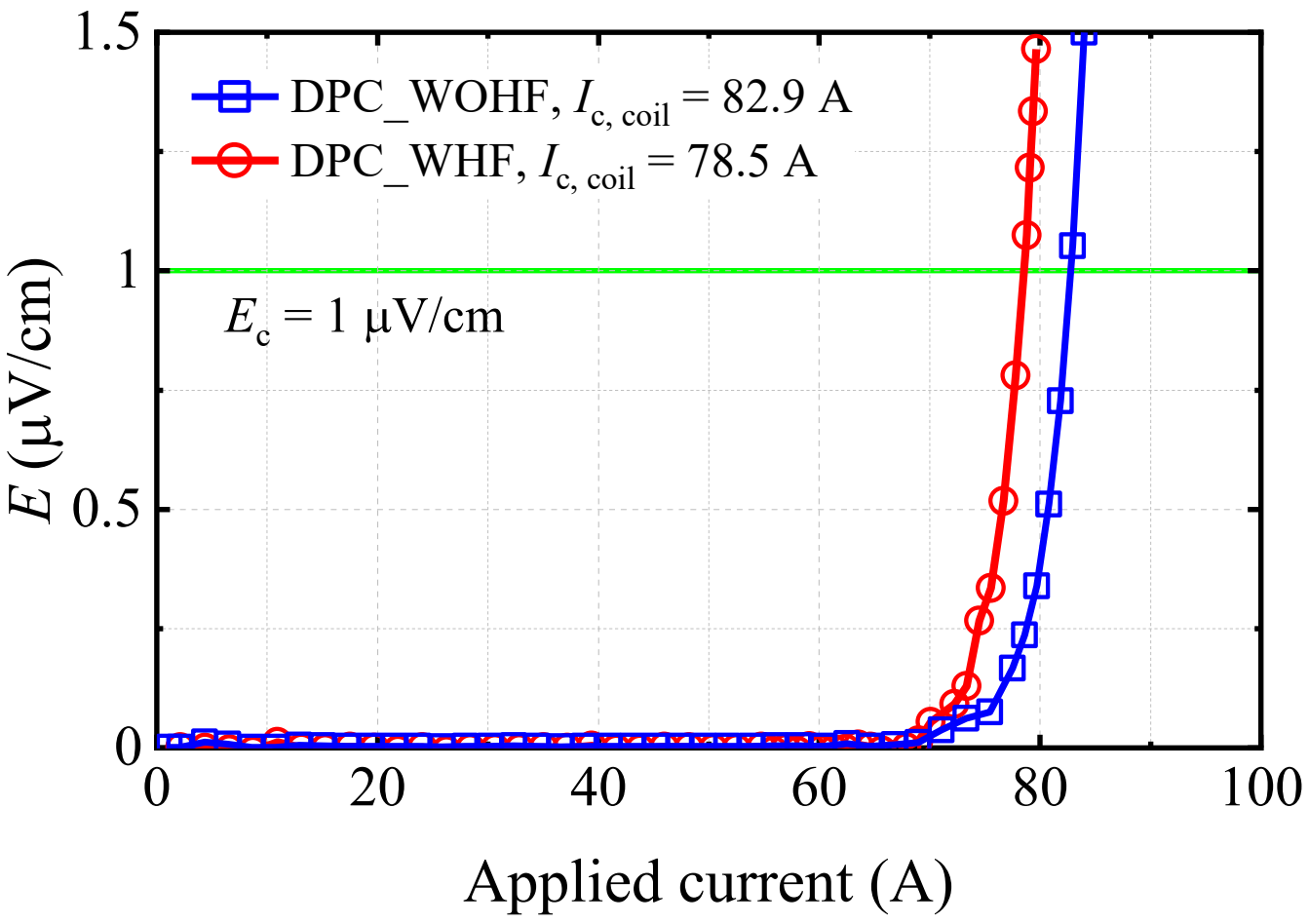

**Figure A1.** Measured self-field critical currents of the DPCs with and without the HF core at 77 K.

## Appendix B. Material properties used in the numerical model

### *B.1*. Critical current of SuperPower tape

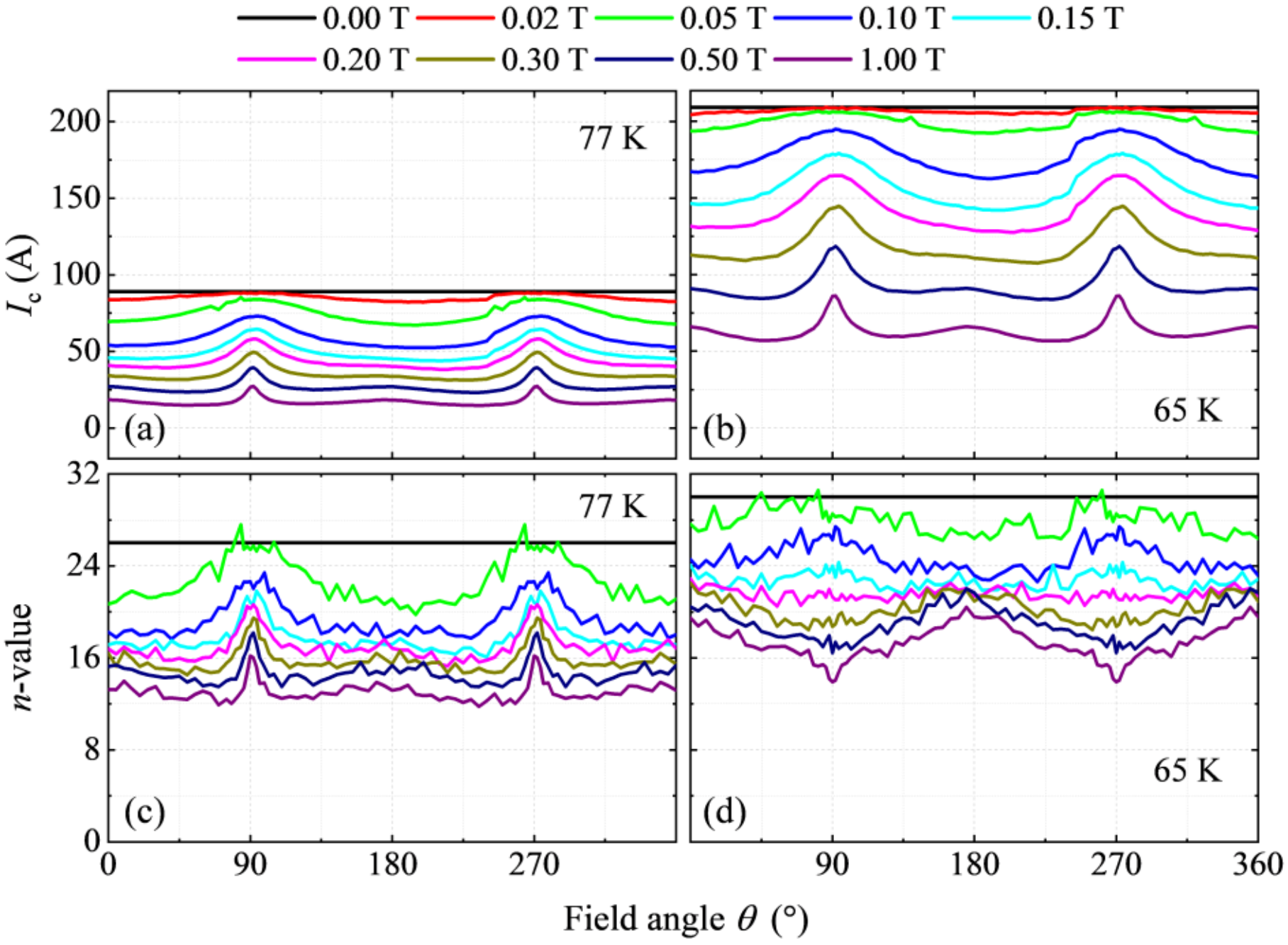

**Figure B1.** Measured $I_c(B, \theta)$ and $n(B, \theta)$ data for SuperPower tape at 77 K and 65 K.

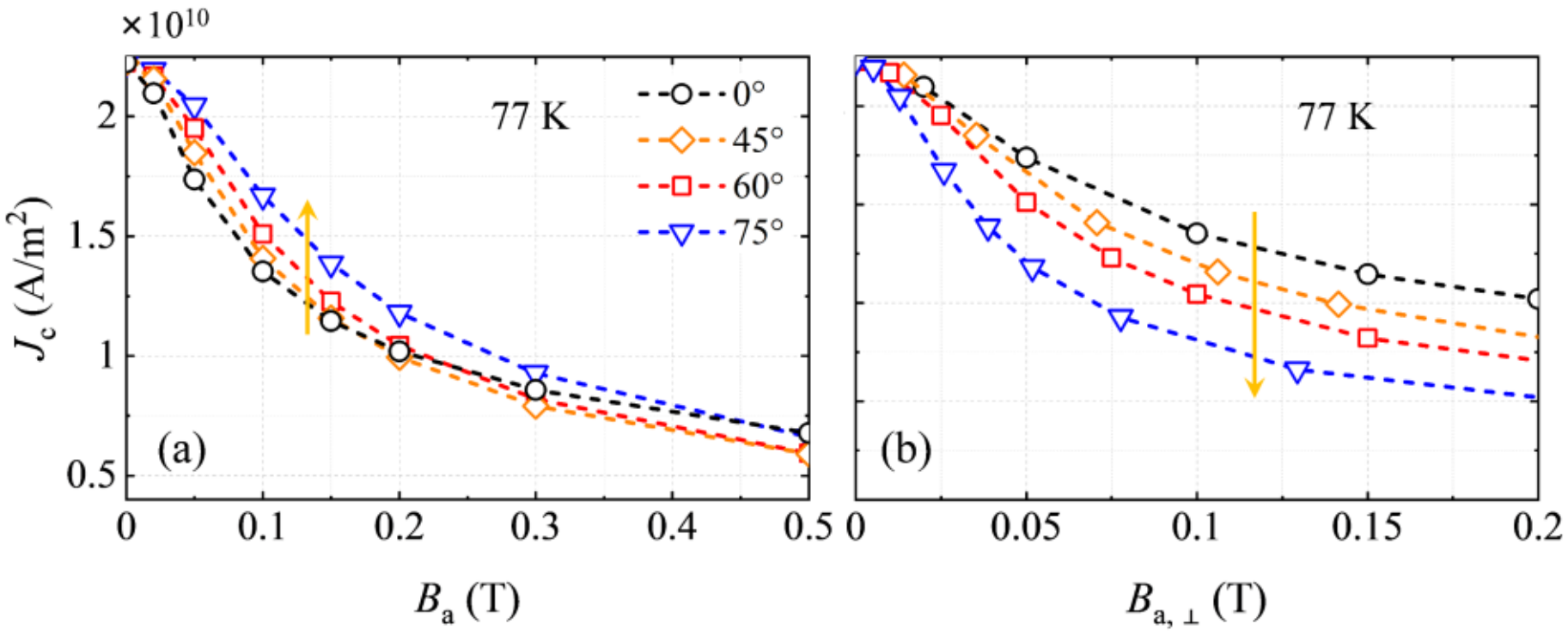

**Figure B2.** Critical current density of the SuperPower tape versus the applied field amplitude ($B_a$) and its perpendicular component ($B_{a, \perp} = B_a \cos\theta$) at 77 K. The arrows indicate the variation trend of $J_c$ as $\theta$ increases from 0° to 75°, with $\theta = 0°$ corresponding to the applied field perpendicular to the wide face of the tape.

### *B.2.* Magnetic characteristics and hysteresis loss of the High Flux material

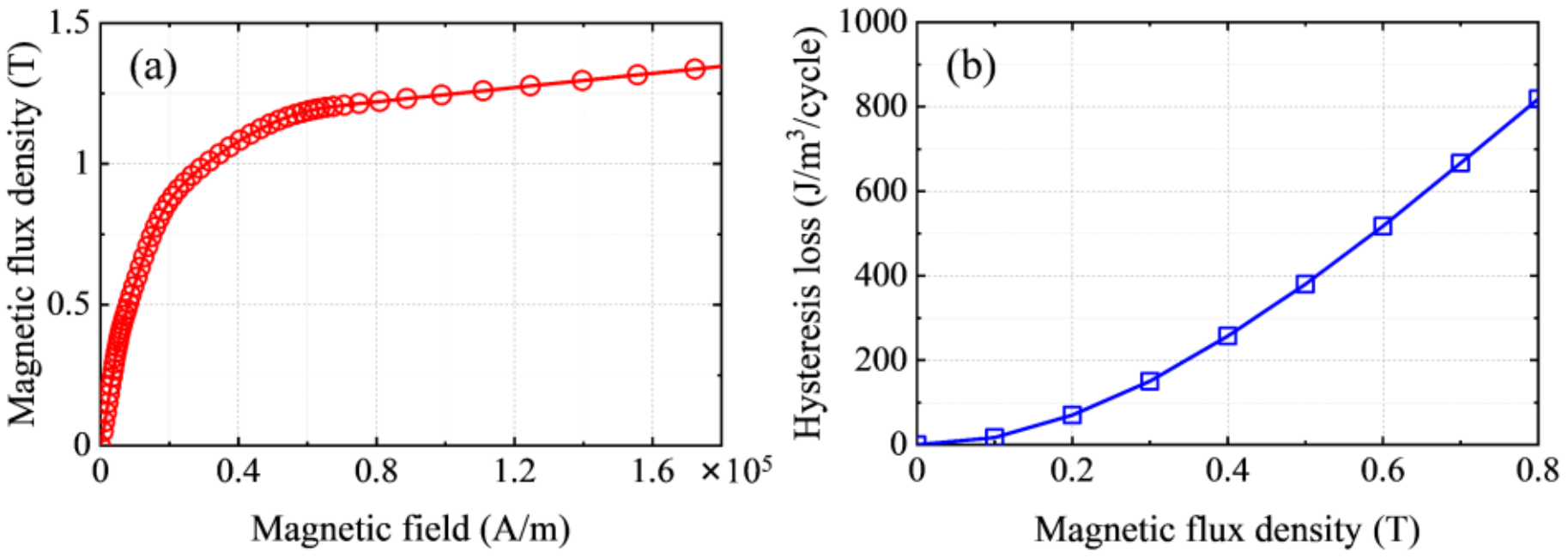

**Figure B3.** Properties of the High Flux material: (a) room-temperature $B$-$H$ curve from the COMSOL database; (b) measured hysteresis loss density per cycle at 77 K.

## Appendix C. Unscaled temperature-dependent losses and dynamic resistance

### *C.1*. Magnetization loss at 77 K and 65 K

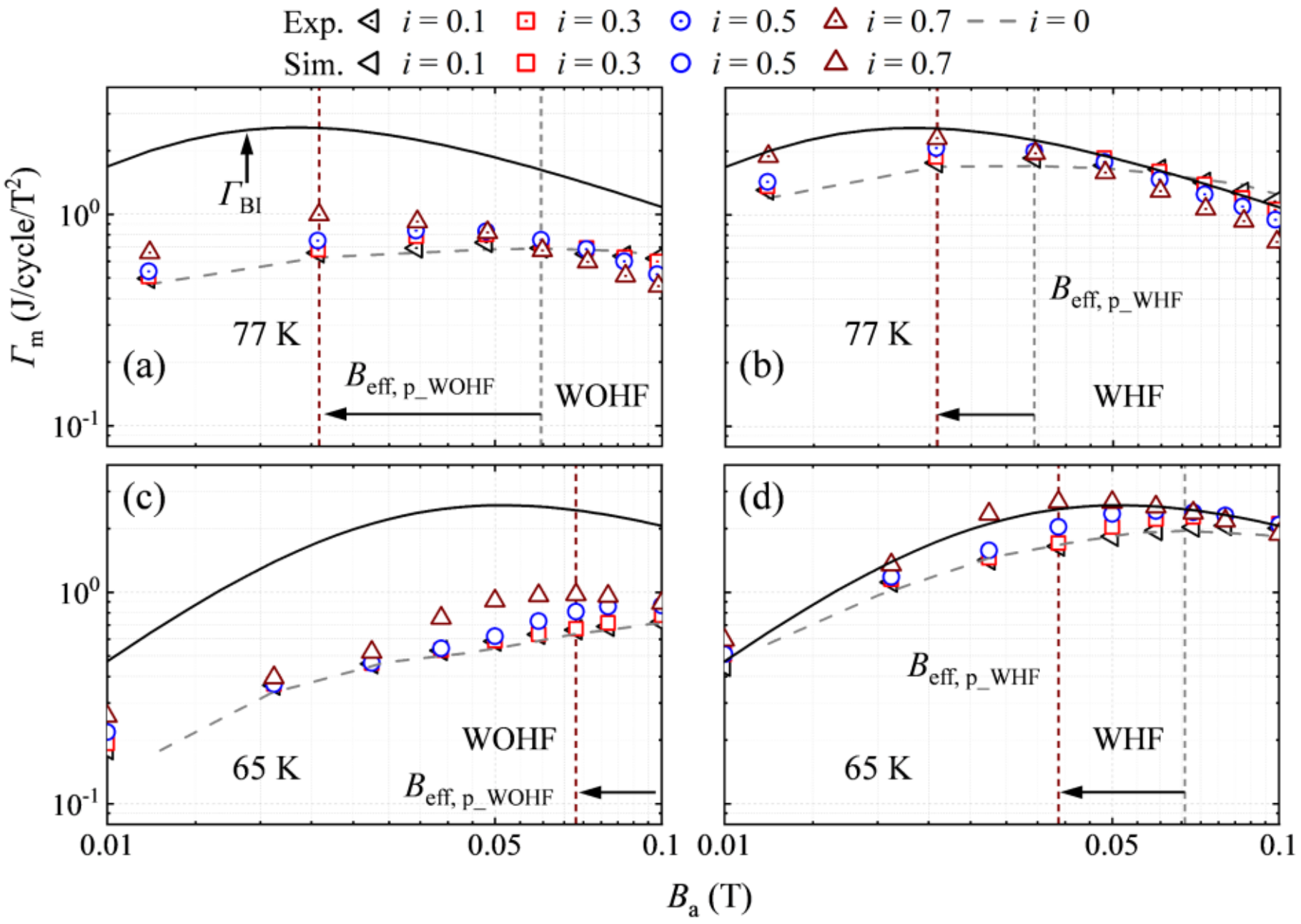

**Figure C1.** Normalized magnetization loss ($\Gamma_m = Q_m/B_a^2$) of DPC_WOHF and DPC_WHF versus $B_a$ at 77 K and 65 K for different load ratios, with $\alpha = 0°$ and $f = 72.73$ Hz. Experimental results are shown at 77 K and for $i = 0$ at 65 K; the remaining 65 K results are simulations.

Figure C1 compares the normalized magnetization loss ($\Gamma_{m_WOHF}$ and $\Gamma_{m_WHF}$) of the DPCs as a function of $B_a$ at 77 K and 65 K ($\alpha = 0°$), with $i$ ranging from 0 to 0.7. The 77 K results and the $i = 0$ results at 65 K are experimental, while the remaining 65 K results are numerical. At 65 K, $i$ is defined using the $I_{c, coil}$ values calculated by the 3D ***T-A*** model (192.3 A for DPC_WOHF and 181.8 A for DPC_WHF). Both DPC_WOHF and DPC_WHF exhibit the same qualitative temperature dependence: cooling from 77 K to 65 K decreases $\Gamma_m$ in the low-field regime but increases it in the high-field regime. For DPC_WHF, the HF-core hysteresis contribution remains more than one order of magnitude smaller than the superconducting-coil contribution and does not materially affect this trend.

### *C.2*. Dynamic resistance and total loss at 65 K

Figures C2(a) and (b) present the simulated dynamic resistance of DPC_WOHF and DPC_WHF, respectively, at 65 K with $\alpha = 0°$, together with the single-tape analytical results. Compared with the corresponding 77 K results in figure 8, both DPCs at 65 K exhibit a higher $B_{th}$, lower $R_{dyn}$, and a smaller linear-region slope at a given $i$. Figures C2(c) and (d) present the simulated normalized total loss of the two DPCs at 65 K. Compared with the corresponding 77 K results in figure 11, cooling from 77 K to 65 K lowers $\Gamma_{tot}$ near 10 mT but raises it near 100 mT for both DPCs.

Overall, the results in Appendix C show that both DPCs exhibit the same qualitative temperature-dependent trends, while HF-core coupling changes the loss and dynamic-resistance magnitudes within the investigated range.

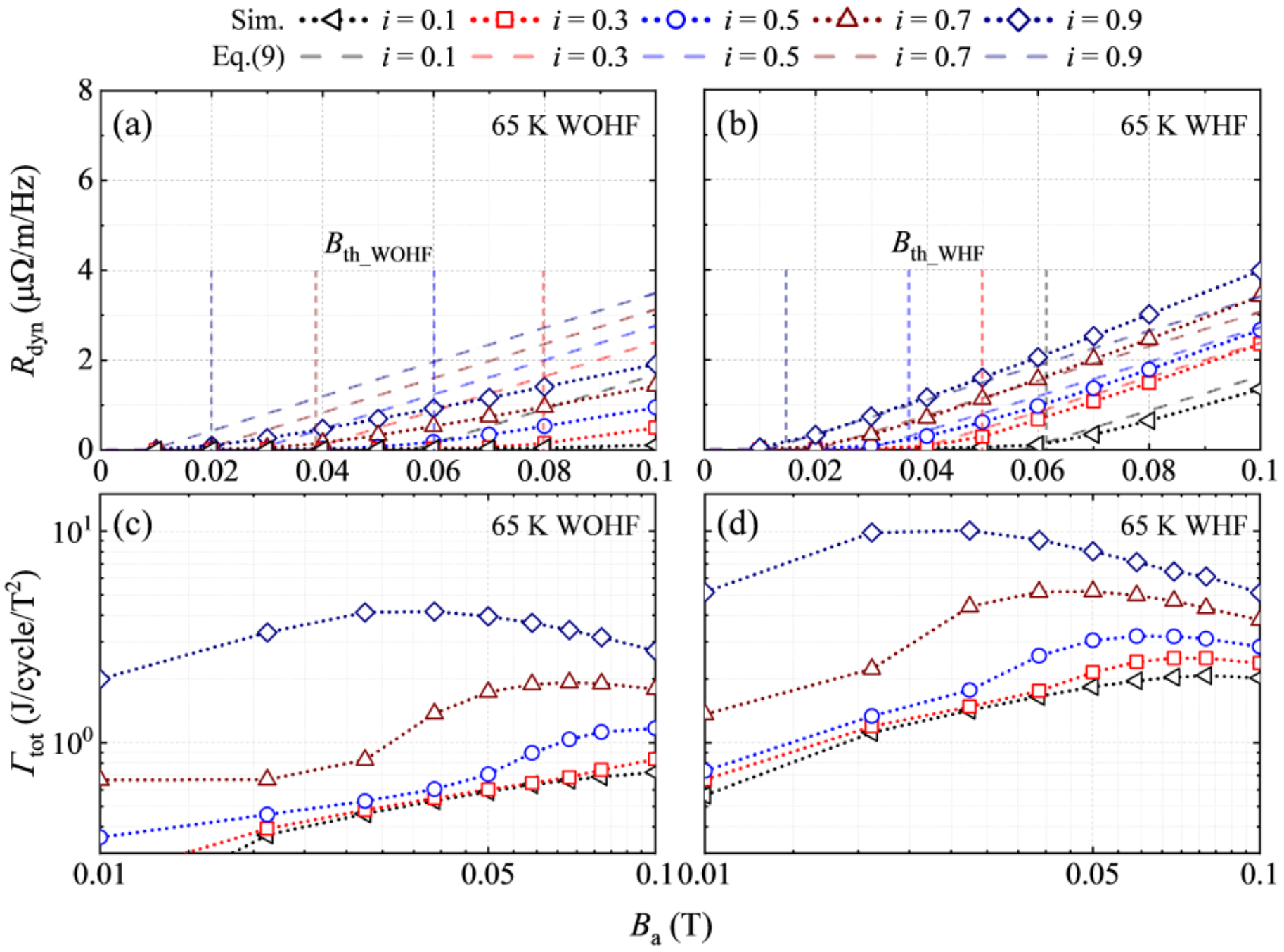

**Figure C2.** Simulated dynamic resistance and normalized total loss of the two DPCs versus $B_a$ at 65 K for $\alpha = 0°$ and $f$ = 72.73 Hz. (a) and (c) correspond to the DPC_WOHF; (b) and (d) correspond to the DPC_WHF.